\documentclass[aps,prd,reprint,superscriptaddress,floatfix]{revtex4-2}

\usepackage{amsmath,amssymb}
\usepackage{graphicx}
\usepackage{booktabs}
\usepackage[hidelinks]{hyperref}
\usepackage{cleveref}
\crefname{figure}{Fig.}{Figs.}
\crefname{table}{Table}{Tables}
\crefname{equation}{Eq.}{Eqs.}
\crefname{appendix}{Appendix}{Appendices}
\crefname{section}{Sec.}{Secs.}
\usepackage{physics}
\usepackage[dvipsnames]{xcolor}

\newcommand{\FSR}{\mathrm{FSR}}
\graphicspath{{figures/}{./}}

\begin{document}
\raggedbottom

\title{Complex-reflectivity measurement, mode mismatch, and back-reflection in serial optical cavities for gravitational-wave detectors}

\author{Jacques Ding}
\email{ding@apc.in2p3.fr}
\affiliation{Universit\'e Paris Cit\'e, CNRS, Astroparticule et Cosmologie, F-75013 Paris, France}
\affiliation{Corps des Mines, Mines Paris, Universit\'e PSL, France}

\author{Liu Tao}
\affiliation{Universit\'e Paris Cit\'e, CNRS, Astroparticule et Cosmologie, F-75013 Paris, France}

\author{Yuhang Zhao}
\affiliation{Universit\'e Paris Cit\'e, CNRS, Astroparticule et Cosmologie, F-75013 Paris, France}
\affiliation{Institute for Gravitational Wave Astronomy, Henan Academy of Sciences, Zhengzhou, 450046, China}

\author{Isander Ahrend}
\affiliation{Universit\'e Paris Cit\'e, CNRS, Astroparticule et Cosmologie, F-75013 Paris, France}

\author{Michael Hartman}
\affiliation{Universit\'e Paris Cit\'e, CNRS, Astroparticule et Cosmologie, F-75013 Paris, France}

\author{Leon Vidal}
\affiliation{Universit\'e Paris Cit\'e, CNRS, Astroparticule et Cosmologie, F-75013 Paris, France}

\author{Matteo Barsuglia}
\affiliation{Universit\'e Paris Cit\'e, CNRS, Astroparticule et Cosmologie, F-75013 Paris, France}
\author{Eleonora Capocasa}
\affiliation{Universit\'e Paris Cit\'e, CNRS, Astroparticule et Cosmologie, F-75013 Paris, France}

\begin{abstract}

Fabry--Perot cavities are ubiquitous in gravitational-wave detectors. Among the various applications, they are used to rotate the squeezing ellipse as a function of Fourier frequency to reduce quantum noise across the detection band. In configurations with detuned signal recycling, such as the low-frequency interferometer of the Einstein Telescope, frequency-dependent squeezing may require two filter cavities in series. The effect of such a system on squeezed light is set by its complex reflectivity, which power scans of the individual cavities determine  only indirectly. We measure this quantity directly, in amplitude and phase, with a two-tone heterodyne technique on a tabletop system of two Fabry--Perot cavities, first individually and then in series. The single-cavity responses are consistent with independent power scans. In series, spatial-mode mismatch makes the response deviate from the product of the individual responses, and back-reflection through the Faraday isolator between the cavities forms a spurious cavity that makes the resonances asymmetric. We identify this spurious cavity by actuating three cavity mirrors independently, and reduce its effect by improving the isolation. Both effects must be accounted for when commissioning multi-cavity systems for frequency-dependent squeezing.

\end{abstract}
 
\maketitle

\section{Introduction}

Quantum noise limits the sensitivity of gravitational-wave detectors over much of their observing band. Injecting squeezed vacuum into the output port, as proposed by Caves in 1981 \cite{Caves1981}, can reduce this noise. Broadband reduction, however, requires the orientation of the squeezing ellipse to vary with frequency so that it compensates for the rotation caused by the optomechanical interaction between the optical field and the suspended interferometer mirrors. This rotation can be achieved by reflecting squeezed vacuum from a detuned Fabry--Perot cavity, known as a filter cavity. The different phase shifts imparted to the upper and lower sidebands cause the squeezing ellipse to rotate by an angle that varies with frequency~\cite{Kimble2001,Kwee2014}. This principle was first demonstrated at megahertz frequencies with a tabletop cavity~\cite{Chelkowski2005}, then at audio frequencies in suspended filter cavities~\cite{Oelker2016,McCuller2020,Zhao2020}. It has since been implemented in Advanced Virgo and Advanced LIGO~\cite{Acernese2023,Ganapathy2023} and considered for an upgrade of KAGRA~\cite{Zhao2026KAGRA}.
For a tuned interferometer, such as those of current detectors, a single filter cavity approximates the required rotation well~\cite{Khalili2010,Evans2013}.
The low-frequency interferometer of the proposed Einstein Telescope (ET-LF)~\cite{ETDesignReport2020} instead uses detuned signal recycling to reshape its optical response. The required rotation then has a more complex frequency dependence, which a single filter cavity no longer approximates well. Two filter cavities in series, or an equivalent three-mirror coupled-cavity system, can produce this frequency dependence and compensate for the optomechanical effects of the detuned interferometer~\cite{Jones2020ETQuantumNoise,Peng2024ETSqueezing,Ding2025}.

The rotation of the squeezing ellipse is determined by the complex reflectivity of the system (i.e. the amplitude and phase of the reflected field) rather than by reflected power alone \cite{Kimble2001,Kwee2014,McCuller2021}. The squeezing gain is sensitive to errors in this rotation: an error of a few degrees can cost several decibels of squeezing~\cite{Ding2025}. In systems of multiple cavities, mode mismatch between the cavities further degrades the squeezing~\cite{Ding2025,KunsBrown2026}. The complex reflectivity of a cavity can be inferred indirectly from the so-called \textit{resonance scans}, in which the relative frequency between the laser and the cavity resonance is swept while the transmitted and reflected powers are recorded. These scans allow one to estimate the cavity linewidth and the beam coupling with the cavity mode, which can be used to infer the complex reflectivity from the Fabry--Perot cavity equations. The phase of the reflected field, however, is not measured directly. Moreover, measurements of individual cavities do not test whether their responses combine as expected once the full system is assembled. 

Several techniques have been proposed to measure the complex reflectivity directly. Slagmolen et al. demonstrated a phase-sensitive technique based on radio-frequency modulation and demodulation to measure the amplitude and phase of the reflected field \cite{Slagmolen2000}, while Spector and Kozlowski used a probe field and a local oscillator injected from opposite ends of the cavity \cite{Spector2024}. A closely related technique uses an audio diagnostic field, detected against an external local oscillator, to probe the frequency-dependent response experienced by squeezed states \cite{Ganapathy2022ADF}.

To our knowledge, the complex reflectivity of two cavities in series has not previously been measured directly. In this work, we measure it, for two cavities individually and in series, from the beatnote in reflection between a local oscillator and a frequency-shifted probe derived from the same laser, as the probe frequency is swept across resonance.

We identify two effects that make the actual response differ from the ideal product of the individual cavity reflectivities.  First, imperfect matching of the measurement beams to the eigenmode of either cavity introduces \textit{spatial mismatch}. The resulting higher-order transverse-mode content can experience a different complex reflectivity and alter the measured response \cite{Grebien2026Hyperloss}. Second, imperfect optical isolation lets a weak field reflected by the second cavity return to the first, forming a spurious cavity that makes the resonances asymmetric.

The paper is structured as follows. In \cref{sec:exp-setup}, we present the experimental setup. In \cref{sec:characterization_single}, we characterize both cavities independently by resonance scans and heterodyne measurements to also determine their complex responses.  In \cref{sec:characterization_two}, we measure the two-cavity response and show that due to mode mismatch, it can deviate significantly from the naive product of the individual responses.  In \cref{sec:feedback}, we model and mitigate asymmetric perturbations due to spurious back-reflection between the two cavities. Finally, in \cref{sec:conclusion}, we summarize the results and discuss the prospects for frequency-dependent squeezing in gravitational-wave detectors.

\begin{figure}[t]
\centering
\includegraphics{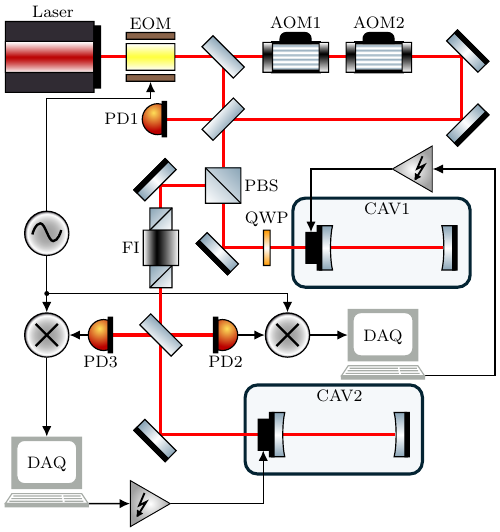}
\caption{Experimental set-up.  The electro-optic modulator (EOM) generates the PDH sidebands, and AOM1 and AOM2 set the probe--LO frequency offset.  A polarizing beam splitter (PBS) and quarter-wave plate (QWP) separate the CAV1 incident and reflected fields.  The Faraday isolator (FI) transmits the fields from CAV1 to CAV2 and rejects the field returning from CAV2.  PD1 monitors the probe--LO phase lock; PD2 and PD3 provide the reflection readouts in, respectively, the single- and two-cavity configurations. Their signals, demodulated at the EOM frequency, give the PDH error signals, which the data-acquisition and control system (DAQ) feeds back to the cavity piezo actuators through high-voltage amplifiers.}
\label{fig:setup}
\end{figure}

\section{Experimental setup and measurement principle}
\label{sec:exp-setup}
An illustration of the experimental setup is shown in \cref{fig:setup}.  A $1064\,\mathrm{nm}$ laser is divided into a local-oscillator (LO) field and a probe field.  Two acousto-optic modulators (upshift and downshift) impart a frequency offset $ f_{\rm pr}$ on the probe field relative to the LO, and a phase-locked loop stabilizes their relative phase after recombination using the beatnote on PD1 of \cref{fig:setup}.  The two cavities are each $L = 30\,\mathrm{cm}$ long, corresponding to a free spectral range of $f_\text{FSR} = c/2L = 500\,\mathrm{MHz}$, where $c$ is the speed of light.  An electro-optic modulator supplies $10\,\mathrm{MHz}$ Pound--Drever--Hall (PDH) sidebands to lock both cavities on resonance to the LO frequency \cite{Drever1983} (using PD2 for the first cavity, CAV1, and PD3 for the second cavity CAV2). Independent length controls hold one or both cavities resonant with the LO while the probe--LO frequency offset $f_{\rm pr}$ is swept.

The PBS and QWP separate the incident and reflected fields from CAV1.  In the forward path, the CAV1 reflection passes through the FI and is incident on CAV2.  The FI rejects the backward CAV2 reflection so that the two cavities form, in principle, a one-way cascade. Residual leakage through this isolation path is studied in \cref{sec:feedback}.

At the start of each measurement sequence, we record, on PD3, the beatnote (between the probe and the LO) amplitude and phase over the full probe-frequency range, first with both cavities bypassed, then with the relevant cavities in the optical path. We then normalize the resonant data point by point to this reference, removing the common response of the optical propagation path and readout electronics. Amplitude and phase are acquired in consecutive measurement series: the amplitude is obtained by off-setting the demodulation frequency away from $f_{\rm pr}$ by 5 Hz and measuring its peak-to-peak amplitude, while the phase is obtained by demodulating at $f_{\rm pr}$ with a demodulation phase that cancels the DC component of the demodulated signal. 

\begin{figure}[!t]
\centering
\includegraphics{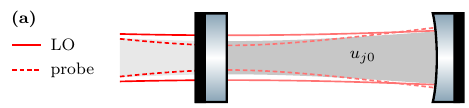}\\[3pt]
\includegraphics{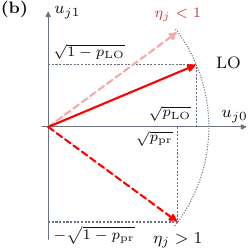}\hfill\includegraphics{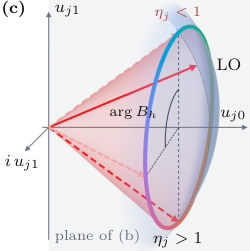}\\[2pt]
\includegraphics{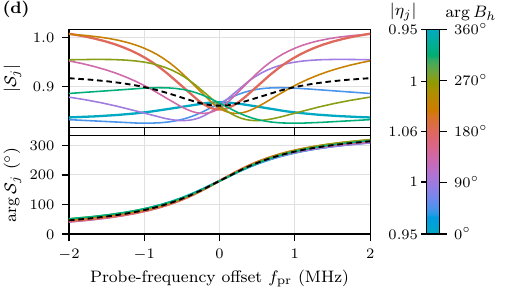}
\caption{Mode mismatch and the coefficient $\eta_j$. (a)~Cavity mode $u_{j0}$ (gray), and LO (solid) and probe (dashed) with larger and smaller waists, drawn fainter inside the cavity as if it were absent. Widths exaggerated. (b)~LO and probe as unit vectors (tips on the dotted unit circle) in the plane of $u_{j0}$ and one higher-order mode $u_{j1}$. $B_0$ and $B_h$ are the products of their horizontal and of their vertical components; a probe on the LO's side (light) gives $B_h>0$. (c)~The same plane with the axis $i\,u_{j1}$, for complex amplitudes: probes with the same $p_{\rm pr}$ lie on a cone around $u_{j0}$, whose rim lies on the unit sphere (shaded). Rotating the probe (light) changes $\arg B_h$, given by the colour of the rim. Probes on the rim reach the bound of \cref{eq:eta-bound-main}; power in other higher-order modes would move the probe inside it. (d)~Amplitude and phase of \cref{eq:single-operator-reduction} for probes around a rim, coloured as in (c), with the CAV2 parameters of \cref{tab:cavity-parameters} and $R_j=0.053$; dashed: matched beams. The colour bar gives both $\arg B_h$ and $|\eta_j|$. Only $\arg B_h=0^\circ$ and $180^\circ$ (thick), where $\eta_j$ is real, give a symmetric amplitude.}
\label{fig:mode-mismatch}
\end{figure}

\begin{figure*}[!t]
\centering
\begin{minipage}{0.48\textwidth}
\centering
\textbf{(a)}\\[0.15em]
\includegraphics[width=\linewidth]{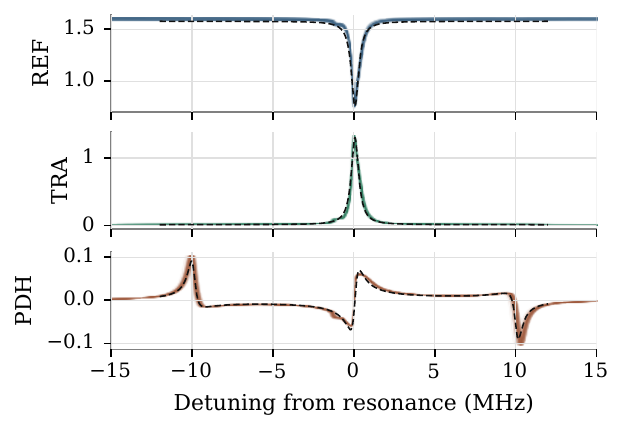}
\end{minipage}\hfill
\begin{minipage}{0.48\textwidth}
\centering
\textbf{(b)}\\[0.15em]
\includegraphics[width=\linewidth]{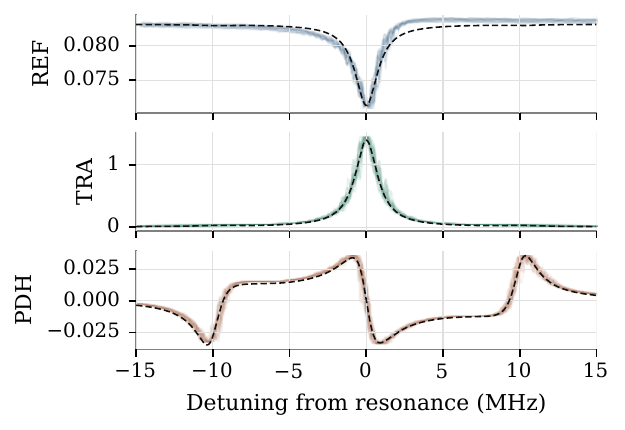}
\end{minipage}
\par\vspace{0.5em}
\begin{minipage}{0.48\textwidth}
\centering
\textbf{(c)}\\[0.15em]
\includegraphics[width=\linewidth]{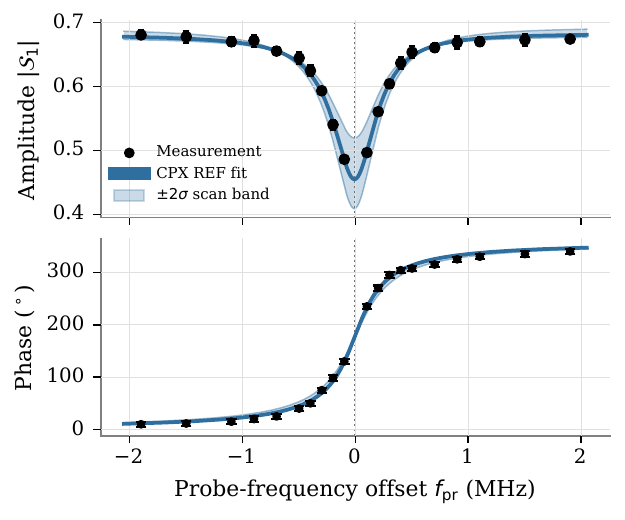}
\end{minipage}\hfill
\begin{minipage}{0.48\textwidth}
\centering
\textbf{(d)}\\[0.15em]
\includegraphics[width=\linewidth]{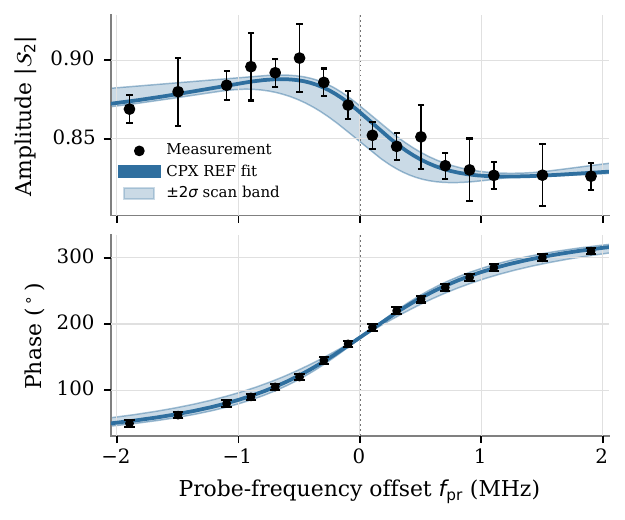}
\end{minipage}
\caption{Single-cavity characterization, with CAV1 in the left column and CAV2 in the right column. (a),(b) Reflected power, transmitted power, and PDH error signal. Faint colored curves show individual scans; (b) displays, for each of the 17 increasing sweeps, the second of its two resonance crossings, while Table~\ref{tab:cavity-parameters} and the band in (d) use all 34 selected crossings. Black dashed curves correspond to fits in (a) and (b). (c),(d) Amplitude and unwrapped phase of the LO-probe beatnote in reflection. Black points show the measurements, taken with a $100\,\mathrm{kHz}$ electronics high-pass to separate the optical beatnote from the DC reflected powers. Blue curves are joint fits to \cref{eq:single-operator-reduction}. The light-blue band shows the $\pm 2\sigma$ spread using the parameters $(T_{\rm in},\Lambda)$ fitted from the scans in (a) and (b).}
\label{fig:single-cavity}
\end{figure*}

If all the different optical modes are matched, the complex response of cavity $j\in\{1,2\}$ is
\begin{equation}
\mathcal{S}_j^{(0)}(f_{\rm pr})
=r_j^*(0)r_j(f_{\rm pr})
\label{eq:heterodyne}
\end{equation}
where $r_j$ is the complex reflectivity coefficient of the fundamental mode.  The measured quantities are the amplitude and phase of this complex response.
We recall that for a two-mirror cavity~\cite{Siegman1986} with input- and end-mirror transmissions $T_{\rm in}$ and $T_{\rm end}$, and round-trip loss $\Lambda$,
\begin{equation}
\begin{aligned}
r(f_{\rm pr})
&=\frac{\sqrt{1-T_{\rm in}}-\sqrt{(1-T_{\rm end})(1-\Lambda)}e^{i\phi}}
 {1-\sqrt{(1-T_{\rm in})(1-T_{\rm end})(1-\Lambda)} e^{i\phi}}
\end{aligned}
\label{eq:cavity}
\end{equation}
with $\phi=2\pi{f_{\rm pr}}/{f_{\FSR}}$.
We consider $T_{\rm end}\ll \Lambda, T_{\rm in}$ for both cavities.

With mode mismatch, the LO and probe are not pure fundamental modes of the cavity [\cref{fig:mode-mismatch}(a)]. We describe their transverse profiles by normalized vectors $\ket{a}$ and $\ket{b}$ and expand them in the orthonormal transverse eigenmodes $\ket{u_{jn}}$ of cavity $j$, with $n=0$ the fundamental mode. The reference beat, recorded with the cavity bypassed, is the overlap of the two fields,
\begin{equation}
\braket{a}{b}=\sum_{n\ge0}\braket{a}{u_{jn}}\braket{u_{jn}}{b}=B_0+B_h,
\label{eq:beat-split}
\end{equation}
where
\begin{equation*}
B_0=\braket{a}{u_{j0}}\braket{u_{j0}}{b},\qquad B_h=\sum_{n\ge1}\braket{a}{u_{jn}}\braket{u_{jn}}{b}
\end{equation*}
are the beats between the fundamental-mode components and between the higher-order-mode components. If no higher-order mode is resonant within the probe sweep, the cavity reflects the higher-order modes with unit magnitude and frequency-independent phases, which cancel in the beat; we therefore set them to zero. The cavity then reflects a field at offset $f$ from resonance with the matrix
\begin{equation}
\mathcal R_j(f)=r_j(f)\,\Pi_j+\bar\Pi_j,
\label{eq:cavity-operator}
\end{equation}
where $\Pi_j=\ket{u_{j0}}\bra{u_{j0}}$ projects onto the fundamental mode and $\bar\Pi_j=I-\Pi_j$, with $I$ the identity, onto the higher-order modes, so that $B_0=\bra{a}\Pi_j\ket{b}$ and $B_h=\bra{a}\bar\Pi_j\ket{b}$. With the LO on resonance and the probe at offset $f_{\rm pr}$, the normalized response is
\begin{equation}
\begin{aligned}
\mathcal S_j&=\frac{\bra{a}\mathcal R_j^\dagger(0)\mathcal R_j(f_{\rm pr})\ket{b}}{\braket{a}{b}}
=\frac{B_0\,\mathcal S_j^{(0)}+B_h}{B_0+B_h}\\
&=1+\eta_j\,(\mathcal S_j^{(0)}-1),
\end{aligned}
\label{eq:single-operator-reduction}
\end{equation}
with
\begin{equation}
\eta_j=\frac{B_0}{B_0+B_h}.
\label{eq:eta-def}
\end{equation}

Mode mismatch thus enters the response only through the complex overlap coefficient $\eta_j$. Let $p_{\rm LO}=|\braket{u_{j0}}{a}|^2$ and $p_{\rm pr}=|\braket{u_{j0}}{b}|^2$ be the fractions of LO and probe power in the fundamental mode. If the two beams have the same transverse profile, i.e.\ $\ket{a}=\ket{b}$, $B_0=p_{\rm LO}=p_{\rm pr}$ and $B_h=1-B_0$, so $\eta_j=B_0\in[0,1]$ is the fraction of power in the fundamental mode. In general, the profiles differ, and $\eta_j$ depends on the complex ratio $B_h/B_0$.

Let us first examine the simpler case where this ratio is real. Then $\eta_j<1$ if $B_h/B_0>0$, where the higher-order-mode beat adds to the reference beat, and $\eta_j>1$ if $-1<B_h/B_0<0$, where it partly cancels it. For example, for beams centered on the cavity axis with their waists at the cavity waist, but of sizes $w_{\rm LO}$ and $w_{\rm pr}$ instead of the cavity-mode size $w_0$ (Appendix~\ref{app:multimode}),
\begin{equation*}
\frac{B_h}{B_0}=\frac{\varepsilon_{\rm LO}\,\varepsilon_{\rm pr}}{1-\varepsilon_{\rm LO}\,\varepsilon_{\rm pr}},
\qquad
\varepsilon=\frac{w_0^2-w^2}{w_0^2+w^2},
\end{equation*}
so an LO larger and a probe smaller than the cavity mode, as in \cref{fig:mode-mismatch}(a), give $B_h/B_0<0$ and $\eta_j>1$ [\cref{fig:mode-mismatch}(b)].
More generally, any other phase of $B_h/B_0$ makes $\eta_j$ complex and the amplitude of the response asymmetric about resonance [\cref{fig:mode-mismatch}(d)].

Power scans measure $p_{\rm LO}$ and $p_{\rm pr}$, but not which higher-order modes carry the rest of the power, nor with which phase. They fix $|B_0|=\sqrt{p_{\rm LO}\,p_{\rm pr}}$, while the Cauchy--Schwarz inequality only bounds $|B_h|\le\sqrt{(1-p_{\rm LO})(1-p_{\rm pr})}$, and every $B_h$ within this bound is compatible with the same scans [\cref{fig:mode-mismatch}(c)]. Since $1/\eta_j-1=B_h/B_0$, dividing this bound by $|B_0|$ gives
\begin{equation}
\left|\frac{1}{\eta_j}-1\right|\le R_j\equiv\sqrt{\frac{(1-p_{\rm LO})(1-p_{\rm pr})}{p_{\rm LO}\,p_{\rm pr}}}.
\label{eq:eta-bound-main}
\end{equation}
The scans thus confine $1/\eta_j$ to a disk of radius $R_j$ centered on 1 in the complex plane. In \cref{fig:mode-mismatch}(c), the rim of the cone corresponds to the edge of this disk, $|1/\eta_j-1|=R_j$, and the angle around $u_{j0}$ is $\arg(1/\eta_j-1)=\arg B_h$. In particular, $|\eta_j|\ge1/(1+R_j)$, and for $R_j<1$ also $|\eta_j|\le1/(1-R_j)$.

The power fractions in \cref{eq:eta-bound-main} are much easier to measure, with power scans, than the complex coefficient $\eta_j$, which must be fitted to the complex-reflectivity data. \Cref{eq:eta-bound-main} therefore serves both as a consistency check on the fitted coefficients (\cref{sec:characterization_single,sec:characterization_two}) and as a constraint on the two-cavity fit, whose coefficients the complex-reflectivity data alone cannot determine (\cref{sec:characterization_two}).

\section{Characterization of a single cavity}
\label{sec:characterization_single}

We first check our model for the complex reflectivity (CPX REF) on each cavity separately. To determine the parameters of the cavities independently from the beat-note measurement, we scan each cavity with only the LO field present and record the transmitted and reflected DC powers. We calibrate the frequency axis using the PDH modulation sidebands for CAV1 and the known free spectral range between successive longitudinal resonances for CAV2. For each cavity, we jointly fit the transmitted and reflected power scans and the PDH error signal with a steady-state Fabry--Perot cavity model, fixing the end-mirror transmission to its nominal value $T_{\mathrm{end}}=7.8\,\mathrm{ppm}$. Because the cavities are strongly overcoupled, the fit determines the input-mirror transmission and round-trip loss. The results are summarized in \cref{tab:cavity-parameters}.

\begin{table}[t]
\centering
\small
\setlength{\tabcolsep}{2.7pt}
\caption{Cavity parameters from power scans and complex reflectivity (CPX REF) measurements. The quoted scan spreads are twice the sample standard deviations from 103 resonance crossings for CAV1 and 34 for CAV2. FWHM values use the high-finesse approximation.}
\label{tab:cavity-parameters}
\begin{tabular}{@{}lrrr@{}}
\toprule
Cavity & $T_{\rm in}$ (\%) & $\Lambda$ (ppm) & FWHM (MHz) \\
\midrule
CAV1, scan       & $0.579\pm0.059$ & $1086\pm139$ & $0.547\pm0.053$ \\
CAV1, CPX REF    & $0.534$         & $1027$        & $0.507$        \\
CAV2, scan & $2.256\pm0.331$ & $893\pm148$ & $1.866\pm0.273$ \\
CAV2, CPX REF & $2.119$ & $793$ & $1.749$ \\
\bottomrule
\end{tabular}
\end{table}

The power-scan and complex-reflectivity characterizations are compared in \cref{fig:single-cavity}. Panels (a) and (b) show the three scan signals for CAV1 and CAV2, respectively.

For the beat-note measurement, we sweep the probe over approximately $\pm2\,\mathrm{MHz}$, as shown for CAV1 and CAV2 in \cref{fig:single-cavity}(c) and (d). In the power scans of both cavities, the nearest higher-order-mode resonances lie about $60\,\mathrm{MHz}$ from the fundamental, far outside this sweep, as assumed for \cref{eq:single-operator-reduction}. We fit each response with \cref{eq:single-operator-reduction}, with $\mathcal S_j^{(0)}$ evaluated at $f_{\rm pr}-f_{0j}$, where $f_{0j}$ is a residual detuning from resonance, for example from an offset in the cavity lock. We write $\eta_{j,\mathrm{single}}$ for the coefficient of \cref{eq:eta-def} of the isolated cavity, to distinguish it from the two-cavity coefficients of \cref{sec:characterization_two}.

We fit the amplitude and phase jointly for each cavity. For CAV1, the fit gives $|\eta_{1,\mathrm{single}}|=1.004$ and $\arg\eta_{1,\mathrm{single}}=-0.41^\circ$. 

CAV2 exhibits an asymmetric amplitude profile across resonance, as shown in \cref{fig:single-cavity}(d). The joint fit gives $|\eta_{2,\mathrm{single}}|=0.958$ and $\arg\eta_{2,\mathrm{single}}=1.69^\circ$. This small, nonzero phase causes the asymmetry. With a real $\eta_j$, the amplitude of \cref{eq:single-operator-reduction} is symmetric about resonance; a complex $\eta_j$, which arises from mode mismatch when $B_h/B_0$ is not real (\cref{sec:exp-setup}), mixes the dispersive part of $\mathcal S_j^{(0)}$ into the amplitude. With the fitted phase, \cref{eq:single-operator-reduction} reproduces both the amplitude asymmetry and the phase response, and the multimode simulation of Appendix~\ref{app:multimode} reproduces the asymmetry for mismatched Gaussian beams. For both cavities, the parameters inferred from the CPX REF measurements agree with the power-scan characterization within the observed scan-to-scan spread, as summarized in \cref{tab:cavity-parameters}.

Both fits satisfy the power-scan bound of \cref{eq:eta-bound-main}. For CAV1 ($p_{\rm LO}=98.5\%$, $p_{\rm pr}=94.5\%$), $R_1=0.030$, while the fitted coefficient gives $|1/\eta_{1,\mathrm{single}}-1|=0.008$. For CAV2 ($p_{\rm LO}=92.4\%$, $p_{\rm pr}=86.5\%$), the two values are 0.11 and 0.053.

\section{Characterization of the two-cavity system}
\label{sec:characterization_two}

\begin{figure}[!t]
\centering
\includegraphics[width=\linewidth]{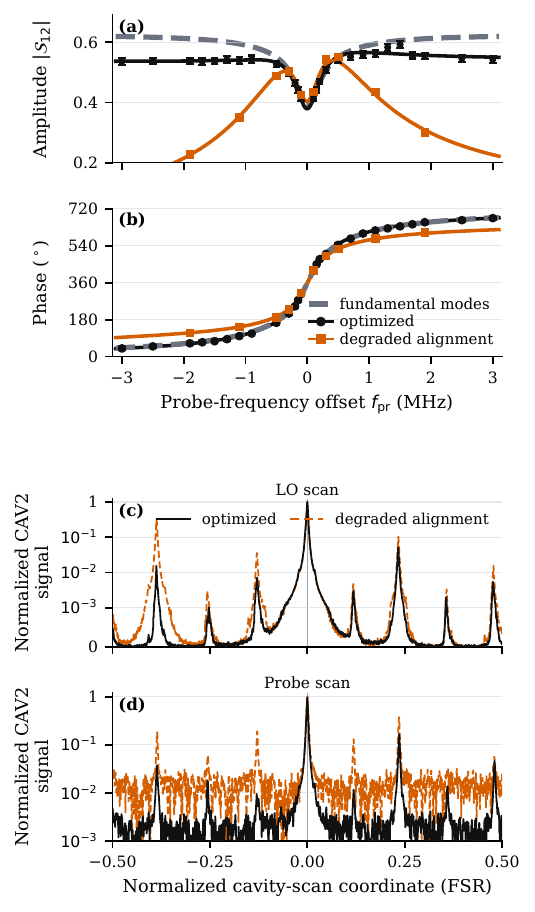}
\caption{Two-cavity response and transverse-mode content.  (a),(b) Beat amplitude and phase with optimized alignment (black circles) and after degrading the alignment using a steering mirror (orange squares).  The phase in (b) is unwrapped.  The dashed curve is the fundamental-mode product in \cref{eq:product-limit} (overlapped with the black fit in (b)); the solid curves are the effective factorized fit in \cref{eq:two-cavity-fit}, with scan-constrained cavity coefficients.  (c),(d) are CAV2 power transmission scans of the LO and probe before (black solid) and after (orange dashed) the alignment degradation.  The traces are independently baseline-subtracted and normalized to their fitted fundamental resonances, so the floors do not represent absolute detector noise.  All traces are selected from the same scan direction to avoid direction-dependent piezo-scan distortion.  The noisier probe traces are lightly smoothed for visibility, while the quoted modal fractions are calculated from the unsmoothed scans.}
\label{fig:two-cavity}
\end{figure}

After measuring the complex reflectivity of each cavity separately, we measured the complex reflectivity of the two cavities in series (see \cref{fig:setup}). As mentioned above, this configuration is relevant to the characterization of frequency-dependent squeezing systems for detuned gravitational-wave detectors, such as ET-LF. We find that the measured response differs from the product of the individual complex reflectivities expected for an ideal system.

In fact, when the LO, probe, CAV1 and CAV2 are all perfectly aligned and mode-matched, the two reflectivities multiply. The ideal two-cavity beat response is therefore
\begin{equation}
\mathcal{S}_{12}^{(0)}(f_{\rm pr})
=\mathcal{S}_1^{(0)}(f_{\rm pr})
 \mathcal{S}_2^{(0)}(f_{\rm pr}).
\label{eq:product-limit}
\end{equation}
The dashed curves in \cref{fig:two-cavity}(a) and (b) are calculated from cavity parameters characterized by power scans, without fitting the two-cavity
complex-reflectivity data. Even after optimizing the alignment, some mode mismatch remains, as shown by the transmission scans labeled ``optimized'' in \cref{fig:two-cavity}(c) and (d).

In this configuration, the perfectly matched model of \cref{eq:product-limit} already fails to reproduce the measured amplitude response.

To explain the observed response, we extend the model of \cref{sec:exp-setup} to two cavities, each reflecting with the matrix $\mathcal R_j$ of \cref{eq:cavity-operator}. After reflection from CAV1, both beams propagate to CAV2. We describe this propagation by a unitary matrix $U_s$ that maps the transverse modes of CAV1 onto those of CAV2, where $s\in\{\mathrm{opt},\mathrm{deg}\}$ labels the optimized and deliberately degraded inter-cavity alignments described below. The normalized two-cavity response is then
\begin{equation}
\mathcal S_{12}^{(s)}(f_{\rm pr})
=\frac{\langle a\rvert\mathcal R_1^\dagger(0)U_s^\dagger \mathcal R_2^\dagger(0)\mathcal R_2(f_{\rm pr})U_s\mathcal R_1(f_{\rm pr})\lvert b\rangle}{\braket{a}{b}}.
\label{eq:multimode}
\end{equation}
Expanding it with the cavity matrices of \cref{eq:cavity-operator} gives
\begin{equation}
\begin{aligned}
\mathcal{S}_{12}^{(s)}(f_{\rm pr})
={}&1+\eta_1\left(\mathcal S_1^{(0)}-1\right)
+\eta_2^{(s)}\left(\mathcal S_2^{(0)}-1\right)\\
&+\eta_{12}^{(s)}
\left(\mathcal S_1^{(0)}-1\right)
\left(\mathcal S_2^{(0)}-1\right),
\end{aligned}
\label{eq:two-cavity-grouped}
\end{equation}
where the generally complex overlap coefficients generalize $\eta_j$ of \cref{eq:eta-def}. The coefficient $\eta_1$ has the form of \cref{eq:eta-def} for CAV1. The coefficient $\eta_2^{(s)}$ plays the same role for CAV2, modified by the reflection from CAV1 and the inter-cavity propagation. The coefficient $\eta_{12}^{(s)}$ weights the product term and involves only the part of the probe that is in the fundamental mode of both cavities. All three depend on the LO and probe spatial profiles, their matching to the cavities, and the inter-cavity alignment; their explicit expressions are derived in Appendix~\ref{app:multimode}.
We call $\mathcal S_1^{(0)}-1$ and $\mathcal S_2^{(0)}-1$ the single-cavity terms, and their product the cross term.
The expression in \cref{eq:two-cavity-grouped} assumes $r_1(0)\neq0$. At critical coupling of CAV1, where $r_1(0)=0$, the full spatial-overlap expression in \cref{eq:multimode}
must be used. A multimode FINESSE~\cite{brown_2025_12662017} simulation provides an independent check of \cref{eq:two-cavity-grouped}, as described
in Appendix~\ref{app:multimode}. 

Although the model reproduces the data, we remark that it is not possible to unambiguously determine its coefficients from a fit of the complex reflectivity. The reason is that, over our probe-frequency
sweep, the cross term is approximately a linear combination of the two single-cavity terms, up to a small constant
(Appendix~\ref{app:two-cavity-coefficients}). Changes in $\eta_{12}^{(s)}$ can therefore be largely compensated by changes in $\eta_1$ and $\eta_2^{(s)}$, leaving the response nearly unchanged.

However, we can constrain $\eta_1$ and $\eta_2^{(s)}$ using power scans. We did so for two configurations: one with optimized mode matching and one with deliberately degraded mode matching, 
obtained by misaligning a steering mirror
before CAV2.

Degrading the alignment changes both the measured amplitude and phase, as shown by the orange points in \cref{fig:two-cavity}(a) and (b).
The corresponding transmission scans in \cref{fig:two-cavity}(c) and (d) show stronger higher-order-mode resonances relative to
the fundamental.

In the two-cavity configuration, the CAV1 scans give higher-order-mode power fractions of $1.2\%$ for the LO and
$5.5\%$ for the probe. The CAV2 scans give fundamental-mode power fractions of $92.6\%$ and $77.2\%$, respectively, in the optimized state, decreasing to $68.2\%$ and $53.8\%$ after degrading the alignment. Since the alignment change occurs downstream of CAV1, $\eta_1$ is unchanged between the two states.

The power scans provide independent bounds on the overlap coefficients. Applied to the CAV1 scans, \cref{eq:eta-bound-main} confines $\eta_1$ to a small region of the
complex plane around unity, with $0.974\leq|\eta_1|\leq1.027$; the CAV2 scans bound $\eta_2^{(s)}$ in a similar way (Appendix~\ref{app:eta-bound}). We combine this information with the complex-reflectivity data by refitting \cref{eq:two-cavity-grouped} while varying $\eta_1$
over its allowed complex region and leaving $\eta_2^{(s)}$ and $\eta_{12}^{(s)}$ free. The cavity parameters are constrained by independent power scans of each cavity, within their scan-to-scan scatter. The fits give
$0.86\leq|\eta_2^{(\mathrm{opt})}|\leq1.08$ for the optimized case and
$0.53\leq|\eta_2^{(\mathrm{deg})}|\leq0.74$ for the degraded case
(Appendix~\ref{app:two-cavity-coefficients}).

These overlap coefficients should not be identified with the power
fractions measured in the scans. In particular, $\eta_2^{(s)}$ is a complex overlap between the LO and probe fields. It coincides with the CAV2 fundamental-mode power fraction only in the ideal case where both beams are perfectly matched to CAV1. These conditions are not satisfied in our measurements.

As shown in Appendix~\ref{app:two-cavity-coefficients}, over our probe sweep, we can fit the two-cavity complex reflectivity using a factorized form of \cref{eq:two-cavity-grouped}:
\begin{equation}
\mathcal{S}_{12}^{(s)}(f_{\rm pr})
\simeq
\left[\tilde\eta_1\mathcal S_1^{(0)}+(1-\tilde\eta_1)\right]
\left[\tilde\eta_2^{(s)}\mathcal S_2^{(0)}
+(1-\tilde\eta_2^{(s)})\right].
\label{eq:two-cavity-fit}
\end{equation}
This expression contains only two effective coefficients, $\tilde\eta_1$ and $\tilde\eta_2^{(s)}$, but they cannot in general be identified with the overlap coefficients of \cref{eq:two-cavity-grouped}.
They coincide with the overlap coefficients when $\eta_{12}^{(s)}=\eta_1\eta_2^{(s)}$. This condition is satisfied, for example, when the probe is perfectly matched to CAV1, in which case $\eta_1=1$ (Appendix~\ref{app:multimode}).

In our experiment, the probe mismatch to CAV1 is small but nonzero. We therefore tested whether the fitted effective coefficients remain compatible with the power-scan bounds. To do so, we jointly fit \cref{eq:two-cavity-fit} to the optimized and degraded alignment data, using a common $\tilde\eta_1$ and allowing $\tilde\eta_2^{(s)}$ to vary between states. The cavity
parameters are constrained by the same independent power-scan results used above. The fits reproduce the measured amplitude and phase, with
$|\tilde\eta_2^{(\mathrm{opt})}|=0.93$ and
$|\tilde\eta_2^{(\mathrm{deg})}|=0.56$.
 These effective coefficients satisfy the power-scan bounds on the overlap coefficients, including those from the CAV2 scans, as they must if $\eta_{12}^{(s)}\simeq\eta_1\eta_2^{(s)}$ (Appendices~\ref{app:eta-bound} and~\ref{app:two-cavity-coefficients}).

We find that the effective coefficients $\tilde\eta_2^{(s)}$
can differ from the values of $\eta_2^{(s)}$ obtained by
fitting \cref{eq:two-cavity-grouped} with power-scan constraints
by up to $0.15$ in the optimized state and $0.19$ in the
degraded state. Their magnitudes nevertheless decrease with
degraded alignment, consistent with the trend observed
in the power scans.

For applications to filter-cavity characterization in gravitational-wave
detectors, it is important to note that our measurement probes
the beat between the LO and the probe after both have reflected
from the cavities.
 With mode mismatch, the overlap coefficients, and hence the shape of the response, depend on the matching of both beams. The response therefore differs from what a squeezed field experiences in a gravitational-wave detector, whose homodyne LO does not pass through the filter cavities, and its distortion does not translate directly into a rotation of the squeezing ellipse. In a detector, mismatch acts instead through the matching of the squeezed field to the filter cavities, to the interferometer and to the output mode cleaner~\cite{Kwee2014,McCuller2021,KunsBrown2026}; we return to this point in \cref{sec:conclusion}.

\section{Cavity reflectivity asymmetry from back-reflected light}
\label{sec:feedback}

\begin{figure}[!t]
\centering
\begin{minipage}[t]{0.49\linewidth}
\centering
\makebox[\linewidth][l]{{\footnotesize\bfseries\strut (a)}}
\par\vspace{0.4ex}
\includegraphics[width=\linewidth]{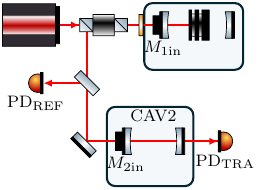}
\end{minipage}\hfill
\begin{minipage}[t]{0.49\linewidth}
\centering
\makebox[\linewidth][l]{{\footnotesize\bfseries\strut (b)}}
\par\vspace{0.4ex}
\includegraphics[width=\linewidth]{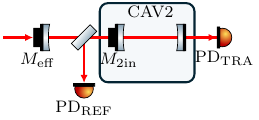}
\end{minipage}
\par\vspace{0.3ex}
\includegraphics[width=\linewidth]{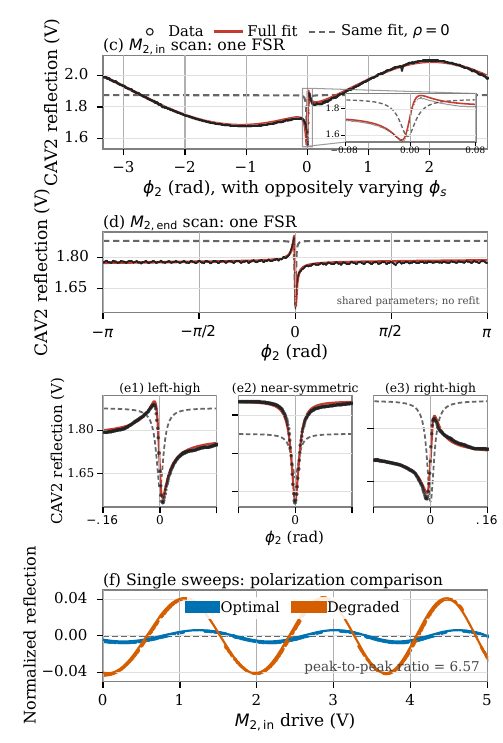} 
\caption{Effect of the spurious cavity generated by back-reflected light.  (a) Experimental setup with the CAV1 end-mirror path blocked.  (b) Equivalent model.  (c) $M_{2\mathrm{in}}$ scan over one FSR; inset is a zoom around resonance.  (d) $M_{2\mathrm{end}}$ scan over one FSR, showing no broadband feature but an asymmetric resonance peak.  In (c,d), points are data, red curves fit the same $\rho$ using \cref{eq:feedback}, and gray dashed curves are isolated-CAV2 controls ($\rho=0$).  (e) Examples of resonances in reflection when scanning $M_{2\mathrm{end}}$: left-high, nearly symmetric, and right-high profiles. (f) Examples of degraded and optimized isolation, by tuning the polarization of the back-reflected light to be rejected by the Faraday isolator.}
\label{fig:feedback}
\end{figure}

Sequential cavities must be optically isolated so that a reflected field does not return back to a neighboring cavity, in a coherent way, producing interference patterns. In our experiment, a Faraday isolator between CAV1 and CAV2 blocks the field reflected by CAV2 before it can return to CAV1, as shown in \cref{fig:setup} and \cref{fig:feedback}(a). However, imperfect rejection by the Faraday isolator can allow part of the CAV2 reflection to reach $M_{1\mathrm{in}}$ and return to CAV2, generating a spurious optical cavity between $M_{1\mathrm{in}}$ and $M_{2\mathrm{in}}$. In this section we discuss the impact of this imperfect optical isolation and the consequences on the characterization of the cavity reflectivity.  

If the reflectivity of CAV1 does not vary during the measurement, for example with its end mirror misaligned, as in our measurements below, or with CAV1 held at a fixed detuning, CAV1 acts as a single mirror, and the system can be modeled as an effective coupled cavity, as shown in \cref{fig:feedback}(b), where the coherent back-reflection is represented by an effective mirror $M_{\mathrm{eff}}$, whose low amplitude reflectivity $\rho$ accounts for the (small) fraction of light back-reflected in the round-trip between $M_{1\mathrm{in}}$ and $M_{2\mathrm{in}}$, including polarization leakage, propagation loss, and spatial overlap. The normalized power on the photodiode in reflection PD$_{\rm REF}$ is
\begin{equation}
\mathcal C_{\rm REF}(\phi_2,\phi_s)
=(1-\rho^2)\left|
\frac{r_2(\phi_2)}
{1-\rho e^{i\phi_s}r_2(\phi_2)}
\right|^2
\label{eq:feedback}
\end{equation}
where $k_0=2\pi/\lambda_0$ is the wavenumber of the carrier field, $r_2(\phi_2)$ is the complex reflectivity of CAV2 (see \cref{eq:cavity}), $\phi_2 = 2 k_0 \Delta L_2$ is the round-trip phase accumulated for a length detuning $\Delta L_2$ with respect to the resonance, and $\phi_s$ is the round-trip phase accumulated in the spurious cavity formed by $M_{\mathrm{eff}}$ and $M_{2\mathrm{in}}$. 

In the absence of back-reflection, the reflection and transmission power scans follow Lorentzian distributions, symmetric around the resonance. In the presence of back-reflection and in the limit $\rho \ll 1$, Appendix~\ref{app:feedback-model} shows that the line shape contains a symmetric Lorentzian contribution plus an antisymmetric contribution proportional to $\rho\sin\phi_s$. Importantly, this means that the distortion of the ideal Lorentzian curve in the reflected \textit{power} scales as the \emph{amplitude} of the back-reflected field. Furthermore, even if $\rho$ is nonzero, the leading antisymmetric term can be compensated by actively controlling the round-trip length between the input mirrors of both cavities $M_{1\mathrm{in}}$ and $M_{2\mathrm{in}}$ to a half-integer multiple of a wavelength. The impact of this antisymmetric contribution on the measured reflected cavity scan is shown in the three subfigures of \cref{fig:feedback}(e), for different values of the phase $\phi_s$. This effect can thus significantly modify the shape of the scan around resonance. In integrated photonics, this is commonly known as the Fano effect \cite{Fan2003,Lian2017} and can similarly arise from a low-finesse cavity formed between the optical fiber and the waveguide.

To test the spurious-cavity model in our setup, we vary the lengths of the spurious cavity and CAV2 in a controlled manner. For this measurement, we misalign the CAV1 end mirror, so that CAV1 effectively acts as a single mirror, $M_{1\mathrm{in}}$. The phases $\delta\phi_s$ and $\delta\phi_2$ of the two cavities can be expressed as: 

\begin{equation}
\begin{pmatrix}
\delta\phi_s\\
\delta\phi_2
\end{pmatrix}
=2k_0
\begin{pmatrix}
-1&1&0\\
0&-1&1
\end{pmatrix}
\begin{pmatrix}
\delta x_{\mathrm{eff}}\\
\delta x_{2\mathrm{in}}\\
\delta x_{2\mathrm{end}}
\end{pmatrix}.
\label{eq:feedback-actuation}
\end{equation}
where $x_{\mathrm{eff}}$ denotes the $M_{1\mathrm{in}}$ actuator coordinate represented by $M_{\mathrm{eff}}$ in the reduced model, and $x_{2\mathrm{in}}$ and $x_{2\mathrm{end}}$ denote the longitudinal displacements of the CAV2 mirrors, all positive along the beam.  

Actuating $M_{1\mathrm{in}}$, represented by $M_{\mathrm{eff}}$, changes only the phase of the spurious cavity and produces a broad, sinusoidal modulation of the reflected power. By contrast, actuating $M_{2\mathrm{end}}$ changes only the CAV2 detuning [\cref{fig:feedback}(d)]. No broad oscillation appears, although the spurious cavity remains evident from the asymmetry of the resonance. Moving the shared mirror $M_{2\mathrm{in}}$ lengthens one cavity while shortening the other, so its scan combines the sharp CAV2 resonance with the broadband feature of the spurious cavity, as observed in \cref{fig:feedback}(c).

We acquired two separate scans, actuating $M_{1\mathrm{in}}$ for one scan and $M_{2\mathrm{in}}$ for the other. We fitted both data sets simultaneously using the full model of \cref{eq:feedback}, with a shared value of $\rho$ and the CAV2 parameters fixed to the independently measured values in \cref{tab:cavity-parameters}. This joint fit gives $\rho \simeq 0.053$. Fitting each scan separately with the same model gives values of $\rho$ within about 1\% of the joint-fit result.

Finally, to confirm that improved optical isolation mitigates back-reflection effects, we scan $M_{2\mathrm{in}}$ first with degraded isolation and then after adjusting the wave plate in front of CAV1 to maximize rejection by the Faraday isolator. The two measurements are shown in \cref{fig:feedback}(f). As expected, optimizing the rejection of the Faraday isolator reduces the asymmetry observed in the previous panels of \cref{fig:feedback}.

\section{Conclusions}
\label{sec:conclusion}

We have measured the complex reflectivity of two Fabry--Perot cavities, individually and in series, using a two-tone heterodyne technique. For each cavity, the measured amplitude and phase are consistent with independent power-scan characterizations once the contribution of off-resonant transverse modes is included.

For the two-cavity system, we verified that the total complex
reflectivity is not predicted by the product of the individual
complex reflectivities. Since spatial-mode mismatch causes
the response to deviate from the ideal case, we have developed
a model including mismatch effects, validated with FINESSE
simulations, which reproduces the observations. This model
contains three coefficients that depend on the spatial overlaps
of the LO and probe fields with the modes of the two cavities.
Although these coefficients cannot be inferred unambiguously
from the complex-reflectivity data alone, we could constrain
two of them with the help of power scans.

We also developed an effective two-coefficient model that fits
the data. Its coefficients coincide with the overlap
coefficients above when the probe is perfectly matched to the first cavity. We found that the fitted effective coefficients satisfy the power-scan bounds on the overlap coefficients. This is
consistent with the small mismatch of the probe into the first cavity observed in our setup. Like the overlap coefficients, the effective ones decrease when the inter-cavity alignment is degraded, so they track the mode matching even though they only approximate the overlap coefficients. Our model thus explains the observed response
while connecting it to independent measurements of
spatial-mode mismatch.

It is important to remark that, because our technique measures the beat between the LO and probe after reflection from the cavities, the measured response depends on the mode matching of both beams to the cavities being characterized. In a frequency-dependent squeezing system, a bright coherent beam co-propagating with the squeezed field, such as one from the
squeezer, could serve as the LO for this diagnostic.
The homodyne LO of a gravitational-wave detector, however, does not pass through the filter cavities, so the matching of the squeezed field to the interferometer and to the output mode cleaner requires separate diagnostics~\cite{McCuller2021,KunsBrown2026}.

The technique is not restricted to resonant cavities: the detuning of each cavity from the LO can be included in the fit, together with the cavity parameters.

We also identified a spurious cavity, formed by residual
back-reflection between the imperfectly isolated cavities,
as the origin of the asymmetric resonances observed in the reflected power.
Improving the Faraday isolation reduced this asymmetry.

The techniques presented here provide complementary tools for
commissioning multi-cavity optical systems, with applications
to frequency-dependent squeezing in gravitational-wave
interferometers. This work is part of a broader experimental program, which aims to demonstrate non-trivial rotation of the squeezing ellipse using two cavities in series and a coupled cavity, and to compare the performance of the two configurations.
\section*{Use of artificial intelligence}

Generative Artificial Intelligence (AI) tools were used at various parts of this work. Our experience is that while these tools accelerated the data analysis and mathematical derivations, human judgment was essential for providing the insights of the relevant physical model of the experiment. For instance, when we first observed the asymmetric line shape (see \cref{fig:feedback}), AI correctly recognized it as a Fano-like profile~\cite{Fan2003,Lian2017} and proposed several possible causes, including spatial filtering or incomplete beam collection~\cite{Gallego2016,MillerEvans2014} and residual amplitude modulation~\cite{Shen2015RAM,Shi2018RAM}. It suggested diagnostic tests of these hypotheses but did not identify imperfect polarization isolation of the Faraday isolator as the true experimental origin. This was found by the authors, who then used AI to derive the mathematical model presented in Appendix~\ref{app:feedback-model}. All AI-generated and AI-assisted analyses and outputs were checked, revised, and validated by the authors. Our experience also shows that artificial intelligence does not necessarily speed up the writing of the manuscript, which needs a strong human intervention in order to become readable and enjoyable by humans and in order to contain all the details required by experimental work and not necessarily encapsulated in the raw data.

\section*{Acknowledgments}
J.D. acknowledges helpful contributions from OpenAI (GPT 5.5-6) and Anthropic (Claude Opus 5.5) for the theoretical models of the two-cavity system (\cref{eq:two-cavity-grouped,eq:two-cavity-fit}) and the effective three-mirror cavity (\cref{eq:feedback,eq:feedback-decomposition-app,eq:feedback-asym-app,eq:feedback-sym-app}), as well as the analysis of the measurements. The authors are fully responsible for the scientific content and integrity of this work. We thank Mikhail Korobko for his careful reading of the manuscript and helpful comments. This work has been supported by Quantum FRESCO (ANR-23-CE31-0004), by the Paris Region, by the Action Thématique GRAM of CNRS/INSU with INP and IN2P3 co-funded by CNES and by the investment programme “France 2030” as part of the IdEx programme (ANR-18-IDEX-0001) implemented by Université Paris Cité, under which the inIdEx project QuanTech@Paris is conducted.

\appendix
\section{From transverse fields to the reduced response}
\label{app:multimode}

\subsection{Modal model}

This appendix specifies the modal model of \cref{sec:exp-setup,sec:characterization_two} and derives the coefficients of \cref{eq:two-cavity-grouped}.  Let $\mathcal H_j$ be the space spanned by the orthonormal transverse eigenmodes $\{\ket{u_{jn}}\}$ of cavity $j$.  In the CAV1 basis $\{\ket{u_{1n}}\}$, the incident LO and probe profiles are
\begin{equation}
\ket{a}=\sum_n a_n \ket{u_{1n}},
\qquad
\ket{b}=\sum_n b_n \ket{u_{1n}}.
\label{eq:modal-vectors}
\end{equation}

The linear operator $\mathcal R_j(f_{\rm pr}):\mathcal H_j\rightarrow\mathcal H_j$ maps the field incident on cavity $j$ to its reflected field and is diagonal in the cavity eigenmode basis. Indeed, each cavity eigenmode \(\ket{u_{jn}}\) acquires its own complex reflectivity \(r_{jn}(f_{\rm pr})\). An incident beam need not coincide with one of these eigenmodes and is generally decomposed into several cavity modes. The operator $U_s:\mathcal H_1\rightarrow\mathcal H_2$ propagates the reflected CAV1 field to the CAV2 input reference plane, where $s\in\{\mathrm{opt},\mathrm{deg}\}$ labels the optimized and deliberately degraded inter-cavity alignments that we use in \cref{fig:two-cavity}. Its matrix elements are the overlaps between the propagated CAV1 eigenmodes and the CAV2 eigenmodes. Thus
\begin{equation}
\begin{aligned}
\mathcal R_j(f_{\rm pr})
&=\sum_n r_{jn}(f_{\rm pr})
\ket{u_{jn}}\!\bra{u_{jn}},\\
(U_s)_{mn}
&=\langle u_{2m}|U_s|u_{1n}\rangle \ \text{i.e.}\ U_s = \sum_{m,n} (U_s)_{m,n} \ket{u_{2m}}\bra{u_{1n}}\\
U_s^\dagger U_s&=I,
\qquad
U_sU_s^\dagger=I .
\end{aligned}
\label{eq:RU-general}
\end{equation}
Here $r_{jn}$ is the complex reflectivity seen by mode $n$, and $r_{j0}=r_j$ is the fundamental-mode reflectivity in \cref{eq:cavity}.  Changing the inter-cavity alignment changes $U_s$. Losses between the cavities cancel out in the normalized beatnote as long as they are the same for all transverse modes; we therefore take $U_s$ unitary, up to a scalar factor. Mode-dependent losses, such as clipping on an aperture, would also change the transverse-mode content and are not included in this model. Therefore, the propagation matrix through the two cavities, of a field at frequency $f$ from the carrier, is $\mathcal R_2(f)U_s\mathcal R_1(f)$. The LO is on resonance of both cavities, while the probe field is detuned from the LO by a frequency $f_{\rm pr}$.

Since the mode spacings are much larger than the linewidths, the higher-order modes see a non-resonant reflection from either cavity, and $\mathcal R_j$ reduces to \cref{eq:cavity-operator}. The reference beat, with both cavities bypassed, is $\braket{a}{b}=\sum_n a_n^*b_n$. The normalized single- and two-cavity responses are then \cref{eq:single-operator-reduction,eq:multimode}.

\subsection{Waist-size mismatch}
\label{app:waist}

For the waist-size example of \cref{sec:exp-setup}, the LO, the probe and the cavity mode are coaxial Gaussian beams with waists $w_{\rm LO}$, $w_{\rm pr}$ and $w_0$ in the same plane. Two normalized Gaussian profiles $g_w$ and $g_{w'}$ of this kind, with waists $w$ and $w'$, overlap as~\cite{KogelnikLi1966}
\begin{equation*}
\braket{g_w}{g_{w'}}=\frac{2ww'}{w^2+w'^2}.
\end{equation*}
Applying this to $B_0=\braket{a}{u_{j0}}\braket{u_{j0}}{b}$ and to $\braket{a}{b}$ gives
\begin{equation*}
\eta_j=\frac{B_0}{\braket{a}{b}}
=\frac{2w_0^2\,(w_{\rm LO}^2+w_{\rm pr}^2)}{(w_0^2+w_{\rm LO}^2)(w_0^2+w_{\rm pr}^2)}
=1-\varepsilon_{\rm LO}\,\varepsilon_{\rm pr},
\end{equation*}
with $\varepsilon$ as in \cref{sec:exp-setup}. Hence
\begin{equation*}
\frac{B_h}{B_0}=\frac{1}{\eta_j}-1=\frac{\varepsilon_{\rm LO}\,\varepsilon_{\rm pr}}{1-\varepsilon_{\rm LO}\,\varepsilon_{\rm pr}}.
\end{equation*}

\subsection{Two-cavity coefficients}

For two cavities, we regroup the terms in powers of $\mathcal{S}^{(0)}_j(f_{\rm pr}) $. We write
\begin{equation}
\begin{aligned}
\mathcal R_1^\dagger(0)
&=\bar\Pi_1+r_1^*(0)\Pi_1,\\
\mathcal R_1(f_{\rm pr})
&=\bar\Pi_1+r_1(f_{\rm pr})\Pi_1\\
&=\left(\bar\Pi_1+\frac{1}{r_1^*(0)}\Pi_1\right)
+\frac{\mathcal S_1^{(0)}(f_{\rm pr})-1}
{r_1^*(0)}\Pi_1,\\
\mathcal R_2^\dagger(0)\mathcal R_2(f_{\rm pr})
&=I+\left[\mathcal S_2^{(0)}(f_{\rm pr})-1\right]\Pi_2 .
\end{aligned}
\label{eq:binary-operators}
\end{equation}
Substitution into \cref{eq:multimode} and direct expansion gives \cref{eq:two-cavity-grouped}.  Its coefficients are
\begin{equation}
\eta_1=
\frac{\bra{a}\Pi_1\ket{b}}
{\braket{a}{b}},
\label{eq:eta-one}
\end{equation}
\begin{equation}
\begin{aligned}
\eta_2^{(s)}
={}&\frac{1}{\braket{a}{b}}
\bra{a}
\left(\bar\Pi_1+r_1^*(0)\Pi_1\right)\!
U_s^\dagger\Pi_2U_s\\
&\qquad\times
\left(\bar\Pi_1+\frac{\Pi_1}{r_1^*(0)}\right) \!
\ket{b}
\end{aligned}
\label{eq:eta-two}
\end{equation}
and
\begin{equation}
\begin{aligned}
\eta_{12}^{(s)}
={}&\frac{1}{r_1^*(0)\braket{a}{b}}\,
\bra{a}
\left(\bar\Pi_1+r_1^*(0)\Pi_1\right) U_s^\dagger\Pi_2U_s\Pi_1\ket{b}.
\end{aligned}
\label{eq:eta-joint}
\end{equation}
The expressions in \cref{eq:eta-one,eq:eta-two,eq:eta-joint} show explicitly that these coefficients are determined by the transverse content of the fields and the inter-cavity mismatch.

The factorized form of \cref{eq:two-cavity-fit} is exact, with $\tilde\eta_1=\eta_1$ and $\tilde\eta_2^{(s)}=\eta_2^{(s)}$, when $\eta_{12}^{(s)}=\eta_1\eta_2^{(s)}$.
This condition can be satisfied for example when the probe field is well matched to the first filter cavity, so that $\Pi_1 \ket{b} \simeq \ket{b}$ and $\bar\Pi_1 \ket{b} \simeq 0$. Indeed, we then have $\eta_1 \simeq 1$, and from \cref{eq:eta-two} and \cref{eq:eta-joint} we identify $\eta_{12}^{(s)} \simeq \eta_2^{(s)}$. If we also assume that the incident LO beam is well matched to CAV1, we get $\ket{a} \propto \ket{b} \propto \ket{u_{10}}$ so that
\begin{equation}
    \eta_{12}^{(s)} \simeq \frac{\bra{a}U_s^\dagger \Pi_2 U_s \ket{a}}{\braket{a}{a}} = |\bra{u_{20}}U_s \ket{u_{10}}|^2 .
\end{equation}
Otherwise, the effective coefficients differ from the overlap coefficients; Appendix~\ref{app:two-cavity-coefficients} discusses by how much.

\subsection{Multimode FINESSE check}

\begin{figure*}[t]
\centering
\includegraphics[width=\textwidth]{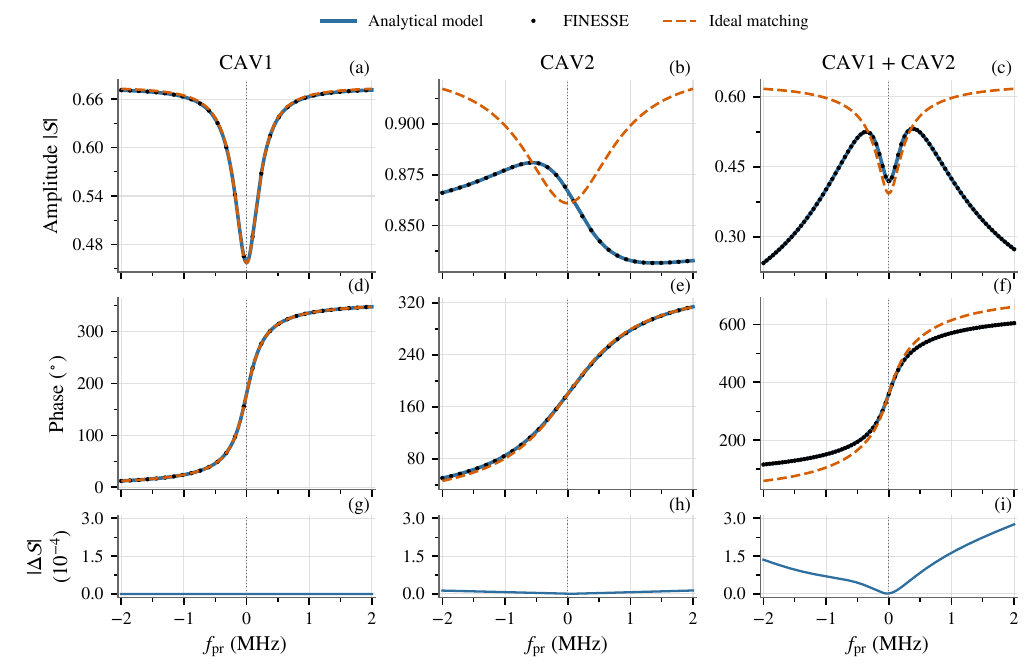}
\caption{Multimode FINESSE check of the reduced heterodyne responses. Columns show CAV1, CAV2, and the two cavities in series; rows show amplitude (a--c), phase (d--f), and absolute complex residual $|\Delta\mathcal S|=|\mathcal S_{\mathrm{FINESSE}}-\mathcal S_{\mathrm{analytical}}|$ (g--i). Blue curves are \cref{eq:single-operator-reduction} for the single cavities and \cref{eq:two-cavity-grouped} for the cascade; black symbols are FINESSE. Orange dashed curves show the ideal matched responses in \cref{eq:heterodyne} for each cavity and their product in \cref{eq:product-limit} for the cascade, in both amplitude and phase. The LO is held on resonance and the probe swept over $\pm2\,\mathrm{MHz}$. The centered Gaussian beams' even Hermite--Gaussian modes are retained through total order 12 for the single cavities and 36 for the cascade, with an adjacent-order spacing of $60\,\mathrm{MHz}$. Transmissions and losses are the CPX REF values in \cref{tab:cavity-parameters}. All mismatches are illustrative, not fitted to the measured data. Residuals use the full simulation grids. A $180^\circ$ display offset is applied only to the single-cavity phases.}
\label{fig:single-cavity-finesse-validation}
\end{figure*}

A multimode FINESSE~\cite{brown_2025_12662017} calculation checks \cref{eq:single-operator-reduction} for incident Gaussian LO and probe beams with different waist sizes and positions. Their projections onto the cavity eigenmodes determine $\eta_j$ without fitting. For the illustrative mismatches in \cref{fig:single-cavity-finesse-validation}, the simulation reproduces the asymmetric CAV2 amplitude and agrees with the reduced response to within $1.4\times10^{-5}$ in amplitude and $9\times10^{-4}\,\mathrm{deg}$ in phase over the $\pm2\,\mathrm{MHz}$ sweep. The two-cavity example in the same figure reproduces the characteristic M-shaped amplitude response and shows a phase departure from the ideal product. With overlap coefficients calculated from the Gaussian fields and inter-cavity propagation, rather than fitted, FINESSE agrees with \cref{eq:two-cavity-grouped} to within $2.7\times10^{-4}$ in amplitude and $2\times10^{-2}\,\mathrm{deg}$ in phase.

\section{\texorpdfstring{Reflection model with a spurious cavity}{Reflection model with a spurious cavity}}
\label{app:feedback-model}

We derive the scalar model used for the reflected-power curves in \cref{fig:feedback} and then give its local limit for weak back-reflection.  All fields are power-normalized complex amplitudes, so that $|E|^2$ is an optical power.  Let $E_0$ be the field incident on $M_{\mathrm{eff}}$ in \cref{fig:feedback}(b), and let $E_{\rm in}$ and $E_{\rm REF}$ be the right- and left-going fields at the CAV2 input reference plane. We obtain the input-output relations
\begin{equation}
E_{\rm REF}=r_2(\phi_2)E_{\rm in},
\qquad
E_{\rm in}=t_{\rm eff}E_0+\rho e^{i\phi_s}E_{\rm REF}.
\label{eq:feedback-boundary-app}
\end{equation}
In the lossless effective-mirror normalization of \cref{fig:feedback}(b), $t_{\rm eff}=\sqrt{1-\rho^2}$.  Eliminating $E_{\rm in}$ and taking the modulus squared gives \cref{eq:feedback}, which we expand as
\begin{equation}
\mathcal C_{\rm REF}(\phi_2,\phi_s)
=
\frac{(1-\rho^2)|r_2(\phi_2)|^2}
{1-2\rho\operatorname{Re}\!\left[e^{i\phi_s}r_2(\phi_2)\right]
+\rho^2|r_2(\phi_2)|^2}. 
\label{eq:feedback-power-app}
\end{equation}

To expose the origin of the asymmetry, consider CAV2 in the high-finesse limit.  The carrier frequency $f_0=c/\lambda_0$ is fixed while a cavity mirror is scanned, so the round-trip phase in CAV2 is
$\phi_2={4\pi\Delta L_2}/{\lambda_0}$, where $\Delta L_2$ is the length detuning due to the scan.
For the remainder of the derivation, we set $T_{2,\rm end}=0$ and write $T=T_{2,\rm in}$, $\Lambda=\Lambda_2$, and $L=L_2$.  We assume $T,\Lambda\ll1$, $\rho\ll1$, and $\Lambda/T\ll1$.  We retain terms linear in $\rho$ and in $\Lambda/T$, but neglect their product and higher orders.  The external phase $\phi_s$ is treated as constant across one CAV2 linewidth.

Let $\omega_0=2\pi f_0$ and introduce the high-finesse angular half-linewidth and normalized length detuning
\begin{equation}
\gamma=\frac{c(T+\Lambda)}{4L},
\qquad
x=\frac{\omega_0\Delta L_2}{\gamma L}
=\frac{2\phi_2}{T+\Lambda}.
\label{eq:feedback-linewidth-app}
\end{equation}
With $T_{2,\rm end}=0$, the round-trip field attenuation in \cref{eq:cavity} is $\alpha_2=\sqrt{1-\Lambda}$.  Expanding that equation in the high-finesse limit at fixed $x$ gives
\begin{equation}
r_2(x)
\simeq
\frac{(\Lambda-T)/(T+\Lambda)-ix}{1-ix}
=1-\frac{2T}{T+\Lambda}\frac{1}{1-ix}.
\label{eq:feedback-rational-app}
\end{equation}
Introducing the even Lorentzian and odd dispersive functions
\begin{equation}
\mathcal L(x)=\frac{1}{1+x^2},
\qquad
\mathcal D(x)=\frac{x}{1+x^2},
\label{eq:feedback-basis-app}
\end{equation}
and using $\Lambda/T\ll1$, we obtain
\begin{align}
r_2(x)
&\simeq
1-2\left(1-\frac{\Lambda}{T}\right)
\left[\mathcal L(x)+i\mathcal D(x)\right],
\label{eq:feedback-components-app}\\
|r_2(x)|^2
&\simeq
1-\frac{4\Lambda}{T}\mathcal L(x).
\label{eq:feedback-power-cavity-app}
\end{align}

For $\rho\ll1$, the injection factor satisfies $1-\rho^2=1+O(\rho^2)$, and \cref{eq:feedback-power-app} becomes
\begin{equation}
\mathcal C_{\rm REF}
\simeq
|r_2|^2
\left[
1+2\rho\operatorname{Re}\!\left(e^{i\phi_s}r_2\right)
\right].
\label{eq:feedback-weak-app}
\end{equation}
Because corrections of order $\Lambda/T$ in the second factor would contribute only at the neglected order $\rho\Lambda/T$,
\begin{equation}
\operatorname{Re}\!\left(e^{i\phi_s}r_2\right)
\simeq
\left[1-2\mathcal L(x)\right]\cos\phi_s
+2\mathcal D(x)\sin\phi_s .
\label{eq:feedback-real-part-app}
\end{equation}
Consequently,
\begin{equation}
\mathcal C_{\rm REF}(x)
\simeq
\mathcal C_{\rm sym}(x)+\mathcal C_{\rm asym}(x),
\label{eq:feedback-decomposition-app}
\end{equation}
where
\begin{align}
\mathcal C_{\rm sym}(x)
={}&
1+2\rho\cos\phi_s
-4\left(\frac{\Lambda}{T}+\rho\cos\phi_s\right)
\mathcal L(x),
\label{eq:feedback-sym-app}\\
\mathcal C_{\rm asym}(x)
={}&
4\rho\sin\phi_s\,\mathcal D(x).
\label{eq:feedback-asym-app}
\end{align}
The isolated cavity contributes the symmetric Lorentzian dip $-4(\Lambda/T)\mathcal L$, while coherent return changes its symmetric depth and adds the antisymmetric dispersive term.  At the retained order, before any per-trace display normalization, the coefficient of $\mathcal D(x)$ vanishes for $\phi_s=0$ or $\pi$ and has extremal magnitude at $\phi_s=\pm\pi/2$; the exact expression in \cref{eq:feedback} shifts these extrema slightly at finite $\rho$.  The discrete resonances in \cref{fig:feedback}(e) are representative samples of the two signs and near cancellation of this term, rather than measurements of its extrema.  Note that a related but distinct sine--cosine dependence on the coherent-feedback phase appears in the effective detuning and bandwidth of signal-recycled gravitational-wave interferometers~\cite{BuonannoChen2003ScalingLaw}.

For completeness, let $x_{\mathrm{eff}}$ be the longitudinal coordinate of
the physical $M_{1\mathrm{in}}$ actuator represented by $M_{\mathrm{eff}}$,
and let $x_{2\mathrm{in}}$ and $x_{2\mathrm{end}}$ be the positions of the
two CAV2 mirrors, increasing along the incident beam.  Since
$L_s=x_{2\mathrm{in}}-x_{\mathrm{eff}}$ and
$L_2=x_{2\mathrm{end}}-x_{2\mathrm{in}}$, their phase increments are given by \cref{eq:feedback-actuation}. In particular, an $M_{2\mathrm{in}}$ displacement gives $\delta\phi_s=-\delta\phi_2$, while the other two actuators vary one phase
at a time.

\section{\texorpdfstring{Power-scan bound on the two-cavity coefficient $\eta_2^{(s)}$}{Power-scan bound on the two-cavity coefficient eta2}}
\label{app:eta-bound}

The coefficient $\eta_2^{(s)}$ of the two-cavity response can be bounded with the CAV2 scans in the same way as $\eta_j$ in \cref{eq:eta-bound-main}. In \cref{eq:eta-two}, the operators around $U_s^\dagger\Pi_2U_s$ are $\mathcal R_1^\dagger(0)=\bar\Pi_1+r_1^*(0)\Pi_1$ and its inverse $\bar\Pi_1+\Pi_1/r_1^*(0)$. Since $r_1(0)$ is real, $\mathcal R_1^\dagger(0)=\mathcal R_1(0)$, and \cref{eq:eta-two} reads
\begin{equation}
\begin{aligned}
\eta_2^{(s)}&=\frac{\bra{A}\Pi_2\ket{B}}{\braket{A}{B}},\\
\ket{A}&=U_s\mathcal R_1(0)\ket{a},
\qquad
\ket{B}=U_s\mathcal R_1(0)^{-1}\ket{b},
\end{aligned}
\label{eq:eta2-cav2-overlap}
\end{equation}
with $\braket{A}{B}=\braket{a}{b}$ since $U_s$ is unitary. This has the form of \cref{eq:eta-def}, with the beats taken between $\ket{A}$ and $\ket{B}$, so \cref{eq:eta-bound-main} bounds $|1/\eta_2^{(s)}-1|$ by $\sqrt{(1-p_A)(1-p_B)/(p_Ap_B)}$, where $p_A$ and $p_B$ are the CAV2 fundamental-mode fractions of $\ket{A}$ and $\ket{B}$. The field $\ket{A}$ is the LO reflected by CAV1 on resonance, whose CAV2 fraction is measured by the LO scans of \cref{fig:two-cavity}(c), taken with CAV1 locked on the LO: $p_A=92.6\%$ and $68.2\%$ in the optimized and degraded states. The field $\ket{B}$, in contrast, is not a physical field: its CAV1-fundamental component is scaled by $1/r_1(0)$ rather than $r_1(0)$. It is therefore not measured. The probe scans of \cref{fig:two-cavity}(d), taken with CAV1 locked on the probe, measure instead the CAV2 fraction $p_{B'}$ of the reflected probe $\ket{B'}=U_s\mathcal R_1(0)\ket{b}$: $p_{B'}=77.2\%$ and $53.8\%$. Splitting the probe into its CAV1 fundamental and higher-order-mode parts, $\ket{b}=\Pi_1\ket{b}+\bar\Pi_1\ket{b}$, the two fields are related by
\begin{equation}
\ket{B}=\frac{\ket{B'}}{r_1(0)^2}-\left[\frac{1}{r_1(0)^2}-1\right]U_s\bar\Pi_1\ket{b}.
\label{eq:B-from-Bprime}
\end{equation}
They are proportional when the probe is matched to CAV1. Otherwise they differ by the probe's CAV1 higher-order-mode part, whose norm is $\sqrt{1-p_{\rm pr}}$, with $p_{\rm pr}$ the probe's CAV1 fundamental-mode fraction ($1-p_{\rm pr}=5.5\%$ in the two-cavity session). Projecting \cref{eq:B-from-Bprime} onto the CAV2 fundamental mode $\ket{u_{20}}$, this part changes the amplitude by at most $[1/r_1(0)^2-1]\sqrt{1-p_{\rm pr}}=0.28$, with $r_1(0)=-0.675$ from \cref{eq:cavity} and the single-cavity values of \cref{tab:cavity-parameters}. With $|\braket{u_{20}}{B'}|^2=p_{B'}\braket{B'}{B'}$ and $|\braket{u_{20}}{B}|^2=p_B\braket{B}{B}$,
\begin{equation}
\begin{aligned}
\sqrt{p_B\braket{B}{B}}&\ge\frac{\sqrt{p_{B'}\braket{B'}{B'}}}{r_1(0)^2}-0.28,\\
\braket{B'}{B'}&=r_1(0)^2p_{\rm pr}+1-p_{\rm pr},\\
\braket{B}{B}&=p_{\rm pr}/r_1(0)^2+1-p_{\rm pr}.
\end{aligned}
\label{eq:pB-lower}
\end{equation}
Hence $p_B\ge0.53$ and $0.33$ in the optimized and degraded states. Since the bound of \cref{eq:eta-bound-main} loosens as $p_B$ decreases, these lower limits give the worst case,
\begin{equation}
0.79\le|\eta_2^{(\rm opt)}|\le1.36,
\qquad
|\eta_2^{(\rm deg)}|\ge0.51.
\label{eq:eta2-scan-bound}
\end{equation}

\section{Effective factorization of the two-cavity response}
\label{app:two-cavity-coefficients}

This appendix shows why the factorized form of \cref{eq:two-cavity-fit} describes our two-cavity data even when $\eta_{12}^{(s)}\neq\eta_1\eta_2^{(s)}$: over our probe sweep, the three terms of \cref{eq:two-cavity-grouped} are nearly linearly dependent, and the factorized form reproduces \cref{eq:two-cavity-grouped} once its coefficients are shifted to effective values. It then compares these effective coefficients with the bounds that the power scans place on the overlap coefficients [\cref{eq:eta-bound-main} and Appendix~\ref{app:eta-bound}].

\subsection{Key relation}

\begin{figure}[t]
\centering
\includegraphics[width=\linewidth]{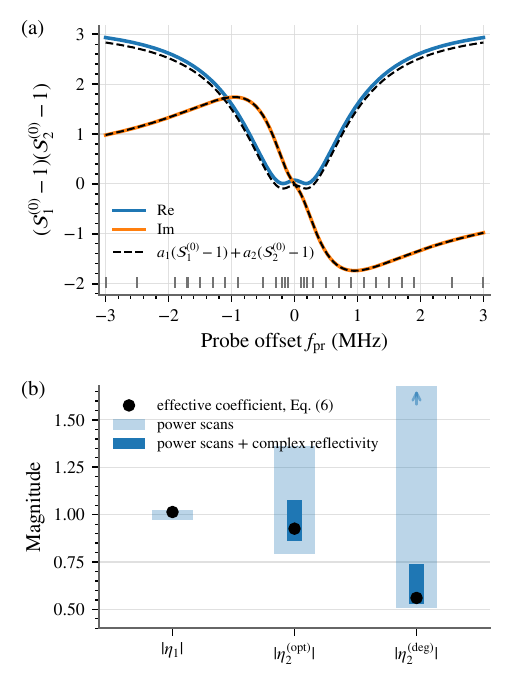}
\caption{(a) Real and imaginary parts of the cross term $(\mathcal S_1^{(0)}-1)(\mathcal S_2^{(0)}-1)$ of \cref{eq:two-cavity-grouped} (solid) and of $a_1(\mathcal S_1^{(0)}-1)+a_2(\mathcal S_2^{(0)}-1)$ from \cref{eq:exact-identity} (dashed), for the single-cavity parameters of \cref{tab:cavity-parameters} (\cref{sec:characterization_single}). The two differ by the constant $a_0=0.10$, to within $0.006$. Ticks mark the measured frequencies. (b) Bounds on the overlap coefficients. Wide bars: power scans alone, with $|\eta_1|$ from the CAV1 scans [\cref{eq:eta-bound-main}] and $|\eta_2^{(s)}|$ from the CAV2 scans [\cref{eq:eta2-scan-bound}], which give no useful upper limit in the degraded state. Narrow bars: values of $|\eta_2^{(s)}|$ allowed by the complex-reflectivity data with $\eta_1$ within its bound [\cref{eq:eta2-ranges}]. Points: effective coefficients fitted with \cref{eq:two-cavity-fit}. If $\eta_{12}^{(s)}=\eta_1\eta_2^{(s)}$, each point must lie within its wide bar.}
\label{fig:two-cavity-degeneracy}
\end{figure}

For $|f_{\rm pr}|\ll f_{\FSR}$ and $T_{{\rm in},j},T_{\rm end},\Lambda_j\ll1$, each fundamental-mode reflectivity in \cref{eq:cavity} is a single pole, with real on-resonance value and FWHM
\begin{equation}
\begin{aligned}
r_j(0)&\simeq\frac{\Lambda_j+T_{\rm end}-T_{{\rm in},j}}{\Lambda_j+T_{\rm end}+T_{{\rm in},j}},\\
\Gamma_j&=\frac{f_{\FSR}}{2\pi}\left(T_{{\rm in},j}+T_{\rm end}+\Lambda_j\right),
\end{aligned}
\label{eq:pole-parameters}
\end{equation}
where $\Gamma_j$ is the FWHM listed in \cref{tab:cavity-parameters}. With the single-cavity values of \cref{tab:cavity-parameters} fitted to the complex reflectivity of each cavity alone (\cref{sec:characterization_single}), $r_1(0)=-0.675$, $r_2(0)=-0.927$, $\Gamma_1=0.507\,\mathrm{MHz}$, and $\Gamma_2=1.749\,\mathrm{MHz}$. Then
\begin{equation}
\mathcal S_j^{(0)}-1=-\left[1-r_j(0)\right]\left[1+r_j(0)L_j\right],
\label{eq:single-pole}
\end{equation}
where $L_j=1/(1-2if_{\rm pr}/\Gamma_j)$, so that
\begin{equation}
\left|\mathcal S_j^{(0)}-1\right|=\left[1-r_j(0)\right]\sqrt{\frac{\left[1+r_j(0)\right]^2+(2f_{\rm pr}/\Gamma_j)^2}{1+(2f_{\rm pr}/\Gamma_j)^2}}.
\label{eq:single-magnitude}
\end{equation}
For our overcoupled cavities, $r_j(0)<0$, and this grows monotonically from $1-r_j(0)^2$ on resonance to $1-r_j(0)$ far from it. The cross term $(\mathcal S_1^{(0)}-1)(\mathcal S_2^{(0)}-1)$ of \cref{eq:two-cavity-grouped} grows in magnitude from $0.08$ on resonance to $3.1$ at the edges of our sweep ($\pm3\,\mathrm{MHz}$), and tends to $[1-r_1(0)][1-r_2(0)]=3.2$ far from resonance [\cref{fig:two-cavity-degeneracy}(a)]. Expanding the product, the cross term is
\begin{equation}
\begin{aligned}
\left(\mathcal S_1^{(0)}-1\right)\left(\mathcal S_2^{(0)}-1\right)
={}&\left[1-r_1(0)\right]\left[1-r_2(0)\right]\\
&\times\left[1+r_1(0)L_1+r_2(0)L_2\right.\\
&\left.\quad+r_1(0)r_2(0)L_1L_2\right].
\end{aligned}
\label{eq:cross-term-expanded}
\end{equation}
Since $\Gamma_1\neq\Gamma_2$, partial fractions give
\begin{equation}
L_1L_2=\frac{\Gamma_1L_2-\Gamma_2L_1}{\Gamma_1-\Gamma_2},
\label{eq:partial-fractions}
\end{equation}
so the last bracket of \cref{eq:cross-term-expanded} becomes $1+k_1r_1(0)L_1+k_2r_2(0)L_2$, with
\begin{equation}
k_1=\frac{\Gamma_1-\left[1+r_2(0)\right]\Gamma_2}{\Gamma_1-\Gamma_2},
\qquad
k_2=\frac{\left[1+r_1(0)\right]\Gamma_1-\Gamma_2}{\Gamma_1-\Gamma_2}.
\label{eq:k-coefficients}
\end{equation}
Eliminating $r_j(0)L_j=-1-(\mathcal S_j^{(0)}-1)/[1-r_j(0)]$ with \cref{eq:single-pole} gives
\begin{equation}
\begin{aligned}
\left(\mathcal S_1^{(0)}-1\right)\left(\mathcal S_2^{(0)}-1\right)
={}&a_0+a_1\left(\mathcal S_1^{(0)}-1\right)\\
&+a_2\left(\mathcal S_2^{(0)}-1\right),
\end{aligned}
\label{eq:exact-identity}
\end{equation}
where
\begin{equation}
\begin{aligned}
a_1&=-\left[1-r_2(0)\right]k_1,
\qquad
a_2=-\left[1-r_1(0)\right]k_2,\\
a_0&=\left[1-r_1(0)\right]\left[1-r_2(0)\right]\left(1-k_1-k_2\right).
\end{aligned}
\label{eq:a-coefficients}
\end{equation}
With the same single-cavity values, $a_0=0.10$, $a_1=0.59$, and $a_2=-2.14$. The cross term is thus a linear combination of the single-cavity terms, up to a small constant [\cref{fig:two-cavity-degeneracy}(a)]. \Cref{eq:exact-identity} is exact for the single-pole form of \cref{eq:single-pole}; with $\mathcal S_j^{(0)}$ computed from the full \cref{eq:cavity}, its two sides differ by less than $0.006$ at the measured frequencies, while the cross term reaches $3.1$.

\subsection{Mapping onto the factorized form}

Substituting \cref{eq:exact-identity} into \cref{eq:two-cavity-grouped} gives
\begin{equation}
\begin{aligned}
\mathcal S_{12}^{(s)}={}&1+a_0\eta_{12}^{(s)}+\left(\eta_1+a_1\eta_{12}^{(s)}\right)\left(\mathcal S_1^{(0)}-1\right)\\
&+\left(\eta_2^{(s)}+a_2\eta_{12}^{(s)}\right)\left(\mathcal S_2^{(0)}-1\right).
\end{aligned}
\label{eq:two-cavity-reduced}
\end{equation}
The factorized form of \cref{eq:two-cavity-fit} is \cref{eq:two-cavity-grouped} with $(\eta_1,\eta_2^{(s)},\eta_{12}^{(s)})$ replaced by $(\tilde\eta_1,\tilde\eta_2^{(s)},\tilde\eta_1\tilde\eta_2^{(s)})$, so it reduces in the same way, with constant term $1+a_0\tilde\eta_1\tilde\eta_2^{(s)}$. With only two free coefficients, it cannot match all three terms of \cref{eq:two-cavity-reduced}. We match the coefficients of $\mathcal S_1^{(0)}-1$ and $\mathcal S_2^{(0)}-1$, which carry the frequency dependence, and leave a mismatch in the constant term, evaluated below. The two coefficients coincide if
\begin{equation}
\begin{aligned}
\tilde\eta_1+a_1\tilde\eta_1\tilde\eta_2^{(s)}&=\eta_1+a_1\eta_{12}^{(s)},\\
\tilde\eta_2^{(s)}+a_2\tilde\eta_1\tilde\eta_2^{(s)}&=\eta_2^{(s)}+a_2\eta_{12}^{(s)}.
\end{aligned}
\label{eq:matching}
\end{equation}
With $t\equiv\eta_{12}^{(s)}-\tilde\eta_1\tilde\eta_2^{(s)}$, \cref{eq:matching} reads
\begin{equation}
\tilde\eta_1=\eta_1+a_1t,
\qquad
\tilde\eta_2^{(s)}=\eta_2^{(s)}+a_2t,
\label{eq:effective-coefficients}
\end{equation}
so the effective coefficients differ from the overlap coefficients by $a_1t$ and $a_2t$. Since $t$ depends on the alignment state, so in principle does $\tilde\eta_1$; the fit of \cref{eq:two-cavity-fit} nevertheless reproduces both states with a common $\tilde\eta_1$. Inserting \cref{eq:effective-coefficients} into the definition of $t$ gives
\begin{equation}
a_1a_2t^2+\left(1+a_1\eta_2^{(s)}+a_2\eta_1\right)t=\eta_{12}^{(s)}-\eta_1\eta_2^{(s)},
\label{eq:t-equation}
\end{equation}
of which we take the root that vanishes with the right-hand side. We call this right-hand side, $\eta_{12}^{(s)}-\eta_1\eta_2^{(s)}$, the departure from factorization. The two expressions then differ only by their constant terms, $a_0\eta_{12}^{(s)}$ and $a_0\tilde\eta_1\tilde\eta_2^{(s)}$, so that
\begin{equation}
\begin{aligned}
\mathcal S_{12}^{(s)}
={}&\left[\tilde\eta_1\mathcal S_1^{(0)}+(1-\tilde\eta_1)\right]
\left[\tilde\eta_2^{(s)}\mathcal S_2^{(0)}+(1-\tilde\eta_2^{(s)})\right]\\
&+a_0t.
\end{aligned}
\label{eq:mapping}
\end{equation}
The factorized form therefore reproduces \cref{eq:two-cavity-grouped} up to the frequency-independent offset $a_0t$; with the full \cref{eq:cavity}, the residual of \cref{eq:exact-identity} adds at most $0.006|t|$. This offset is small compared with the departure: for small departures, \cref{eq:t-equation} gives $t\simeq(\eta_{12}^{(s)}-\eta_1\eta_2^{(s)})/(1+a_1\eta_2^{(s)}+a_2\eta_1)$, and at the fitted values $|a_0t|$ is $0.12$ to $0.16$ times the departure. Without the shift, that is, with $\tilde\eta_1=\eta_1$ and $\tilde\eta_2^{(s)}=\eta_2^{(s)}$, the difference would instead be the departure times the cross term, $(\eta_{12}^{(s)}-\eta_1\eta_2^{(s)})(\mathcal S_1^{(0)}-1)(\mathcal S_2^{(0)}-1)$, up to $3.1$ times the departure.

\subsection{Comparison with the overlap coefficients}

By Appendix~\ref{app:multimode}, the condition $\eta_{12}^{(s)}=\eta_1\eta_2^{(s)}$ holds when the probe is matched to CAV1. Our probe is not perfectly matched: in the two-cavity session, 5.5\% of its power lies in higher-order modes of CAV1. The condition is therefore no longer guaranteed, and the question is whether it still holds approximately. If it held exactly, $t$ would vanish and, by \cref{eq:effective-coefficients}, the fitted effective coefficients would equal the overlap coefficients. The complex-reflectivity data fix only the effective coefficients, but the power scans give independent bounds on the overlap coefficients [\cref{eq:eta-bound-main} and Appendix~\ref{app:eta-bound}]. If $\eta_{12}^{(s)}\simeq\eta_1\eta_2^{(s)}$, the fitted effective coefficients must fall within these bounds.

For $\eta_1$, \cref{eq:eta-bound-main} with the CAV1 higher-order-mode fractions of the probe and LO, 5.5\% and 1.2\%, gives $0.974\le|\eta_1|\le1.027$. For $\eta_2^{(s)}$, the CAV2 scans give $0.79\le|\eta_2^{(\rm opt)}|\le1.36$ and $|\eta_2^{(\rm deg)}|\ge0.51$ [\cref{eq:eta2-scan-bound}]. The fitted effective coefficients, $|\tilde\eta_1|=1.01$, $|\tilde\eta_2^{(\rm opt)}|=0.93$, and $|\tilde\eta_2^{(\rm deg)}|=0.56$, all lie within these bounds [wide bars in \cref{fig:two-cavity-degeneracy}(b)]. They also satisfy the full complex bounds of \cref{eq:eta-bound-main}, with $|1/\tilde\eta-1|=0.01$, $0.08$, and $0.79$, below the radii $0.03$, $0.27$, and $0.97$. The power scans therefore find no inconsistency with the factorization condition. This is only a necessary test: it cannot tell how closely the condition holds.

The power-scan bounds on $\eta_2^{(s)}$ are loose. Combining the bound on $\eta_1$ with the complex-reflectivity data narrows them. We refit \cref{eq:two-cavity-grouped} with complex coefficients, fixing $\eta_1$ in turn on a grid covering the disk of \cref{eq:eta-bound-main} and leaving $\eta_2^{(s)}$ and $\eta_{12}^{(s)}$ free, with the same weighting and cavity constraints as for \cref{eq:two-cavity-fit}. All these fits agree with the curves of \cref{eq:two-cavity-fit} to within 0.8 standard deviations at every measured point, and span
\begin{equation}
0.86\le|\eta_2^{(\rm opt)}|\le1.08,
\qquad
0.53\le|\eta_2^{(\rm deg)}|\le0.74
\label{eq:eta2-ranges}
\end{equation}
[narrow bars in \cref{fig:two-cavity-degeneracy}(b)]. In these fits, $|\eta_2^{(s)}-\tilde\eta_2^{(s)}|$ reaches $0.15$ and $0.19$ in the optimized and degraded states, so the overlap coefficients may differ from the effective ones by up to about 0.2, although $|\eta_2^{(\rm deg)}|<|\eta_2^{(\rm opt)}|$ in every case.

\bibliography{sample}

@article{Slagmolen2000,
  author  = {Bram J. J. Slagmolen and Malcolm B. Gray and Karl G. Baigent and David E. McClelland},
  title   = {Phase-sensitive reflection technique for characterization of a {Fabry--Perot} interferometer},
  journal = {Applied Optics},
  volume  = {39},
  number  = {21},
  pages   = {3638--3643},
  year    = {2000},
  doi     = {10.1364/AO.39.003638}
}

@article{Spector2024,
  author  = {Aaron D. Spector and Todd Kozlowski},
  title   = {Optical cavity characterization with a mode-matched heterodyne sensing scheme},
  journal = {Optics Express},
  volume  = {32},
  number  = {16},
  pages   = {27112--27124},
  year    = {2024},
  doi     = {10.1364/OE.527344}
}

@article{Fan2003,
  author  = {Shanhui Fan and Wonjoo Suh and J. D. Joannopoulos},
  title   = {Temporal coupled-mode theory for the {Fano} resonance in optical resonators},
  journal = {Journal of the Optical Society of America A},
  volume  = {20},
  number  = {3},
  pages   = {569--572},
  year    = {2003},
  doi     = {10.1364/JOSAA.20.000569}
}

@article{Lian2017,
  author  = {Jin Lian and Sergei Sokolov and Emre Y{\"u}ce and Sylvain Combri{\'e} and Alfredo De Rossi and Allard P. Mosk},
  title   = {{Fano} lines in the reflection spectrum of directly coupled systems of waveguides and cavities: Measurements, modeling, and manipulation of the {Fano} asymmetry},
  journal = {Physical Review A},
  volume  = {96},
  number  = {3},
  pages   = {033812},
  year    = {2017},
  doi     = {10.1103/PhysRevA.96.033812}
}

@article{Gallego2016,
  author  = {Jose Gallego and Sutapa Ghosh and Seyed Khalil Alavi and Wolfgang Alt and Miguel Martinez-Dorantes and Dieter Meschede and Lothar Ratschbacher},
  title   = {High-finesse fiber {Fabry--Perot} cavities: Stabilization and mode matching analysis},
  journal = {Applied Physics B},
  volume  = {122},
  pages   = {47},
  year    = {2016},
  doi     = {10.1007/s00340-015-6281-z}
}

@article{MillerEvans2014,
  author  = {John Miller and Matthew Evans},
  title   = {Length control of an optical resonator using second-order transverse modes},
  journal = {Optics Letters},
  volume  = {39},
  number  = {8},
  pages   = {2495--2498},
  year    = {2014},
  doi     = {10.1364/OL.39.002495}
}

@article{Drever1983,
  author  = {R. W. P. Drever and J. L. Hall and F. V. Kowalski and J. Hough and G. M. Ford and A. J. Munley and H. Ward},
  title   = {Laser phase and frequency stabilization using an optical resonator},
  journal = {Applied Physics B},
  volume  = {31},
  number  = {2},
  pages   = {97--105},
  year    = {1983},
  doi     = {10.1007/BF00702605}
}

@article{Shen2015RAM,
  author  = {Hui Shen and Liufeng Li and Jin Bi and Jia Wang and Lisheng Chen},
  title   = {Systematic and quantitative analysis of residual amplitude modulation in {Pound--Drever--Hall} frequency stabilization},
  journal = {Physical Review A},
  volume  = {92},
  number  = {6},
  pages   = {063809},
  year    = {2015},
  doi     = {10.1103/PhysRevA.92.063809}
}

@article{Shi2018RAM,
  author  = {Xiaohui Shi and Jie Zhang and Xiaoyi Zeng and Xiaolong L{\"u} and Kui Liu and Jing Xi and Yanxia Ye and Zehuang Lu},
  title   = {Suppression of residual amplitude modulation effects in {Pound--Drever--Hall} locking},
  journal = {Applied Physics B},
  volume  = {124},
  pages   = {153},
  year    = {2018},
  doi     = {10.1007/s00340-018-7021-y}
}

@article{Ganapathy2023,
  author  = {D. Ganapathy and others},
  title   = {Broadband Quantum Enhancement of the {LIGO} Detectors with Frequency-Dependent Squeezing},
  journal = {Physical Review X},
  volume  = {13},
  pages   = {041021},
  year    = {2023},
  doi     = {10.1103/PhysRevX.13.041021}
}

@article{Ganapathy2022ADF,
  author  = {Dhruva Ganapathy and Victoria Xu and Wenxuan Jia and Chris Whittle and Maggie Tse and Lisa Barsotti and Matthew Evans and Lee McCuller},
  title   = {Probing squeezing for gravitational-wave detectors with an audio-band field},
  journal = {Physical Review D},
  volume  = {105},
  pages   = {122005},
  year    = {2022},
  doi     = {10.1103/PhysRevD.105.122005}
}

@article{Kimble2001,
  author  = {H. J. Kimble and Yuri Levin and Andrey B. Matsko and Kip S. Thorne and Sergey P. Vyatchanin},
  title   = {Conversion of conventional gravitational-wave interferometers into quantum nondemolition interferometers by modifying their input and/or output optics},
  journal = {Physical Review D},
  volume  = {65},
  pages   = {022002},
  year    = {2001},
  doi     = {10.1103/PhysRevD.65.022002}
}

@article{Kwee2014,
  author  = {Patrick Kwee and John Miller and Tomoki Isogai and Lisa Barsotti and Matthew Evans},
  title   = {Decoherence and degradation of squeezed states in quantum filter cavities},
  journal = {Physical Review D},
  volume  = {90},
  pages   = {062006},
  year    = {2014},
  doi     = {10.1103/PhysRevD.90.062006}
}

@article{BuonannoChen2003ScalingLaw,
  author  = {Alessandra Buonanno and Yanbei Chen},
  title   = {Scaling law in signal recycled laser-interferometer gravitational-wave detectors},
  journal = {Physical Review D},
  volume  = {67},
  pages   = {062002},
  year    = {2003},
  doi     = {10.1103/PhysRevD.67.062002}
}

@article{McCuller2020,
  author  = {L. McCuller and C. Whittle and D. Ganapathy and K. Komori and M. Tse and A. Fernandez-Galiana and L. Barsotti and P. Fritschel and M. MacInnis and F. Matichard and K. Mason and N. Mavalvala and R. Mittleman and Haocun Yu and M. E. Zucker and M. Evans},
  title   = {Frequency-Dependent Squeezing for {Advanced LIGO}},
  journal = {Physical Review Letters},
  volume  = {124},
  pages   = {171102},
  year    = {2020},
  doi     = {10.1103/PhysRevLett.124.171102}
}

@article{McCuller2021,
  author        = {L. McCuller and others},
  title         = {{LIGO}'s Quantum Response to Squeezed States},
  journal       = {Physical Review D},
  volume        = {104},
  number        = {6},
  pages         = {062006},
  year          = {2021},
  doi           = {10.1103/PhysRevD.104.062006}
}

@article{Oelker2016,
  author  = {Eric Oelker and Tomoki Isogai and John Miller and Maggie Tse and Lisa Barsotti and Nergis Mavalvala and Matthew Evans},
  title   = {Audio-Band Frequency-Dependent Squeezing for Gravitational-Wave Detectors},
  journal = {Physical Review Letters},
  volume  = {116},
  pages   = {041102},
  year    = {2016},
  doi     = {10.1103/PhysRevLett.116.041102}
}

@article{Zhao2020,
  author  = {Yuhang Zhao and Naoki Aritomi and Eleonora Capocasa and Matteo Leonardi and Marc Eisenmann and Yuefan Guo and Eleonora Polini and Akihiro Tomura and Koji Arai and others},
  title   = {Frequency-Dependent Squeezed Vacuum Source for Broadband Quantum Noise Reduction in Advanced Gravitational-Wave Detectors},
  journal = {Physical Review Letters},
  volume  = {124},
  pages   = {171101},
  year    = {2020},
  doi     = {10.1103/PhysRevLett.124.171101}
}

@article{Acernese2023,
  author        = {F. Acernese and others},
  collaboration = {Virgo Collaboration},
  title         = {Frequency-Dependent Squeezed Vacuum Source for the {Advanced Virgo} Gravitational-Wave Detector},
  journal       = {Physical Review Letters},
  volume        = {131},
  pages         = {041403},
  year          = {2023},
  doi           = {10.1103/PhysRevLett.131.041403}
}

@article{Ding2025,
  author  = {Jacques Ding and Eleonora Capocasa and Isander Ahrend and Fangfei Liu and Yuhang Zhao and Matteo Barsuglia},
  title   = {Performance of multiple filter-cavity schemes for frequency-dependent squeezing in gravitational-wave detectors},
  journal = {Physical Review D},
  volume  = {112},
  pages   = {122001},
  year    = {2025},
  doi     = {10.1103/4s4d-9mb4}
}

@techreport{ETDesignReport2020,
  author      = {{ET Steering Committee Editorial Team}},
  title       = {Design Report Update 2020 for the {Einstein Telescope}},
  institution = {Einstein Telescope},
  year        = {2020},
  url         = {https://apps.et-gw.eu/tds/?r=18715}
}

@article{Jones2020ETQuantumNoise,
  author        = {Philip Jones and Teng Zhang and Haixing Miao and Andreas Freise},
  title         = {Implications of the Quantum Noise Target for the {Einstein Telescope} Infrastructure Design},
  journal       = {Physical Review D},
  volume        = {101},
  number        = {8},
  pages         = {082002},
  year          = {2020},
  doi           = {10.1103/PhysRevD.101.082002}
}

@article{Peng2024ETSqueezing,
  author        = {Xingrui Peng and Denis Martynov and Zonghong Zhu and Teng Zhang},
  title         = {Approaches of Frequency-Dependent Squeezing for the Low Frequency Detector of the {Einstein Telescope}},
  journal       = {Physical Review D},
  volume        = {110},
  number        = {8},
  pages         = {082006},
  year          = {2024},
  doi           = {10.1103/PhysRevD.110.082006}
}

@article{Zhao2026KAGRA,
  author  = {Yuhang Zhao and Marc Eisenmann and Michael Page and Zong-Hong Zhu},
  title   = {Quantum noise reduction schemes for {KAGRA} post-{O5} upgrade},
  journal = {Sci. China Phys. Mech. Astron.},
  volume  = {70},
  number  = {2},
  pages   = {229512},
  year    = {2027},
  doi     = {10.1360/s11433-026-3166-2},
  eprint        = {2608.06229},
  archivePrefix = {arXiv},
  primaryClass  = {hep-ex},
  note    = {in press}
}

@article{Grebien2026Hyperloss,
  author  = {Stephan Grebien and Julian Gurs and Roman Schnabel and Mikhail Korobko},
  title   = {Hyperloss from coherent spatial-mode mixing in quantum-correlated networks},
  journal = {Nature Communications},
  volume  = {17},
  pages   = {7270},
  year    = {2026},
  doi     = {10.1038/s41467-026-75899-5}
}

@article{Caves1981,
  author  = {Carlton M. Caves},
  title   = {Quantum-mechanical noise in an interferometer},
  journal = {Physical Review D},
  volume  = {23},
  pages   = {1693},
  year    = {1981},
  doi     = {10.1103/PhysRevD.23.1693}
}

@misc{brown_2025_12662017,
  author       = {Brown, Daniel David and
                  Freise, Andreas and
                  Cao, Huy Tuong and
                  Ciobanu, Alexei and
                  Gobeil, Jeremie and
                  Green, Anna and
                  Hapke, Paul and
                  Jones, Philip and
                  van der Kolk, Miron and
                  Kuns, Kevin and
                  Leavey, Sean and
                  Perry, Jonathan Warren and
                  Rowlinson, Samuel and
                  Sallé, Mischa},
  title        = {{FINESSE}},
  note         = {Version 3.0a32},
  howpublished = {Zenodo},
  month        = mar,
  year         = 2025,
  doi          = {10.5281/zenodo.12662017},
  url          = {https://doi.org/10.5281/zenodo.12662017},
}

@article{Chelkowski2005,
  author  = {S. Chelkowski and H. Vahlbruch and B. Hage and A. Franzen and N. Lastzka and K. Danzmann and R. Schnabel},
  title   = {Experimental characterization of frequency-dependent squeezed light},
  journal = {Physical Review A},
  volume  = {71},
  pages   = {013806},
  year    = {2005},
  doi     = {10.1103/PhysRevA.71.013806}
}

@article{Khalili2010,
  author  = {F. Ya. Khalili},
  title   = {Optimal configurations of filter cavity in future gravitational-wave detectors},
  journal = {Physical Review D},
  volume  = {81},
  pages   = {122002},
  year    = {2010},
  doi     = {10.1103/PhysRevD.81.122002}
}

@article{Evans2013,
  author  = {M. Evans and L. Barsotti and P. Kwee and J. Harms and H. Miao},
  title   = {Realistic filter cavities for advanced gravitational wave detectors},
  journal = {Physical Review D},
  volume  = {88},
  pages   = {022002},
  year    = {2013},
  doi     = {10.1103/PhysRevD.88.022002}
}

@article{KunsBrown2026,
  author  = {Kevin Kuns and Daniel Brown},
  title   = {Squeezed state degradations due to mode mismatch and thermal aberrations in gravitational wave detectors},
  journal = {Physical Review D},
  volume  = {114},
  number  = {4},
  pages   = {042003},
  year    = {2026},
  doi     = {10.1103/97jj-h679}
}

@book{Siegman1986,
  author    = {A. E. Siegman},
  title     = {Lasers},
  publisher = {University Science Books},
  address   = {Mill Valley, CA},
  year      = {1986}
}

@article{KogelnikLi1966,
  author  = {H. Kogelnik and T. Li},
  title   = {Laser beams and resonators},
  journal = {Appl. Opt.},
  volume  = {5},
  number  = {10},
  pages   = {1550--1567},
  year    = {1966},
  doi     = {10.1364/AO.5.001550}
}

\end{document}